\PassOptionsToPackage{hidelinks}{hyperref}
\documentclass[a4paper,UKenglish,nolineno]{socg-lipics-v2021}

\hideLIPIcs
\AtBeginDocument{\hypersetup{pdfsubject={}}}

\usepackage{todonotes}
\usepackage[hidelinks]{hyperref}
\usepackage{xcolor}
\hypersetup{
    colorlinks=true,
    linkcolor=blue,
    urlcolor=blue,
    citecolor=blue
}
\usepackage{thmtools}
\usepackage{tikz}
\usetikzlibrary{arrows.meta,calc,positioning}
\usepackage{amsmath,amssymb}
\usepackage{booktabs,array}

\title{Deterministic Truly Subquadratic Algorithms for Diameter and Eccentricities in Disk Graphs}
\titlerunning{Deterministic Diameter Algorithms for Disk Graphs}

\author{Sandip Das}
{Indian Statistical Institute, Kolkata, India}
{sandip.das69@gmail.com}
{0000-0001-7565-8593}
{}

\author{Sk Samim Islam}
{University of Electronic Science and Technology of China, Chengdu, China}
{samimislam08@gmail.com}
{0009-0007-8974-5920}
{}

\author{Sangita Saha}
{Indian Statistical Institute, Kolkata, India}
{sangitasaha543@gmail.com}
{}
{}

\author{Tamojit Saha}
{Ramakrishna Mission Vivekananda Educational and Research Institute (RKMVERI)}
{tamojitsaha1@gmail.com}
{}
{}

\authorrunning{S. Das, S. S. Islam, S. Saha, T. Saha}
\Copyright{Sandip Das, Sk Samim Islam, Sangita Saha, and Tamojit Saha}

\EventEditors{}
\EventNoEds{0}
\EventLongTitle{Manuscript prepared in LIPIcs format for SoCG}
\EventShortTitle{}
\EventAcronym{SoCG}
\EventYear{2027}
\EventDate{}
\EventLocation{}
\EventLogo{}
\SeriesVolume{0}
\ArticleNo{0}

\newcommand{\ecc}{\operatorname{ecc}}
\newcommand{\diam}{\operatorname{diam}}

\newcommand{\tO}{\widetilde O}

\newcommand{\cS}{\mathcal S}

\newcommand{\Rep}{\operatorname{Rep}}

\begin{document}
\maketitle

\begin{abstract}
Computing the diameter of a graph and computing all its eccentricities are fundamental problems in the literature. Bringmann, Kisfaludi-Bak, K\"{u}nnemann, Nusser, and Parsaeian raised the question of whether the diameter of pseudodisk graphs can be computed in truly subquadratic time.  Chang, Gao, and Le gave a deterministic $\widetilde O(n^{2-1/18})$-time algorithm for computing an additive-$2$ approximation to the diameter of unit-disk graphs. Recently, Chan, Chang, Gao, Kisfaludi-Bak, Le, and Zheng gave the first truly subquadratic Las Vegas randomized algorithms for computing the exact diameter and all eccentricities of unit-disk graphs in $O^*(n^{2-1/18})$ and $O^*(n^{2-1/20})$ expected time, respectively. However, they left open the question of whether a truly subquadratic-time algorithm exists for computing the exact diameter of disk graphs (intersection graphs of $n$ planar disks with arbitrary radii).

In this paper, we resolve this open question by presenting the
first deterministic truly subquadratic-time algorithm for computing
all eccentricities, and hence the exact diameter, of disk graphs.
Our algorithm runs in $\widetilde O(n^{2-1/104})$ worst-case time.

\end{abstract}

\section{Introduction}\label{sec:intro}

Let $\mathcal D=(D_v)_{v\in V}$ be an indexed family of $n$ closed disks in the plane. A \emph{disk graph} is the intersection graph $G=(V,E)$ of such a family, where two distinct vertices $u,v\in V$ are adjacent if and only if $D_u\cap D_v\ne\varnothing$. A \emph{unit-disk graph} is a disk graph in which all disks have unit radius. In contrast, a disk graph may have disks of arbitrary nonnegative radii. We consider unweighted graphs, so every edge has weight one. For $u,v\in V$, let $d_G(u,v)$ denote the length of a shortest path from $u$ to $v$, with $d_G(u,v)=+\infty$ if no such path exists. The eccentricity of a vertex $v$ is $\ecc_G(v)=\max_{u\in V}d_G(u,v)$, and the diameter of $G$ is $\diam(G)=\max_{v\in V}\ecc_G(v)$. In this paper, the input is the geometric representation of a disk graph, given by the centers and radii of its disks, rather than its explicit edge set, which may have quadratic size.

Computing the diameter and computing all eccentricities are fundamental problems in graph algorithms. For an unweighted graph with $n$ vertices and $m$ edges, running breadth-first search from every vertex computes all eccentricities in $O(n(n+m))$ time. Even for sparse unweighted graphs, the Orthogonal Vectors Conjecture (OVC) rules out an $O(n^{2-\varepsilon})$-time algorithm for computing the exact diameter, for any constant $\varepsilon>0$~\cite{RodittyWilliams2013,VassilevskaWilliams2015}.

For unit-disk graphs, Chan and Skrepetos~\cite{ChanSkrepetos2016} gave a deterministic $O(n^2\sqrt{\log\log n/\log n})$-time algorithm for computing the exact diameter. Although this running-time bound is subquadratic, it is not truly subquadratic.\footnote{A running time is \emph{subquadratic} if it is
$o(n^2)$ and \emph{truly subquadratic} if it is
$O(n^{2-\varepsilon})$ for some fixed constant
$\varepsilon>0$ independent of $n$. For example,
$n^2/\log n$ is subquadratic but not truly subquadratic,
whereas $n^{1.9}$ and $n^{1.9}\log n$ are both truly
subquadratic, since $n^{1.9}\log n=O(n^{1.99})$.} For disk graphs with arbitrary radii, Chan and Skrepetos~\cite{ChanSkrepetos2017,ChanSkrepetos2019} subsequently gave a deterministic $O(n^2\log n)$-time algorithm for computing all-pairs shortest paths, which also computes all eccentricities and the diameter within the same time bound.

Bringmann, Kisfaludi-Bak, K\"{u}nnemann, Nusser, and Parsaeian~\cite{Bringmann2022} asked whether the diameter of pseudodisk graphs can be computed in truly subquadratic time. A family of pseudodisks consists of planar regions bounded by simple closed curves such that the boundaries of any two distinct regions intersect at most twice. Disk graphs form a subclass of pseudodisk graphs. Chang, Gao, and Le~\cite{ChangGaoLe2024} gave a deterministic $\widetilde O(n^{2-1/18})$-time algorithm for approximating the diameter of unit-disk graphs within an additive error of two. Their revised full version~\cite{ChangGaoLe2024Full} improves the additive error to one while retaining the same running time.

For arbitrary-radius disk graphs, Brewer and Wang~\cite{BrewerWang2025} gave a deterministic $O(n\log n)$-time algorithm for single-source shortest paths. Independently, de Berg and Cabello~\cite{deBergCabello2025} obtained the same expected running time, with a deterministic bound of $O(n\log n)$ in their full version. Consequently, all eccentricities and the exact diameter of disk graphs can be computed deterministically in $O(n^2\log n)$ time. For the more general class of constant-complexity pseudodisk graphs, de Berg, Jansen, and Lamme~\cite{deBergJansenLamme2026} gave a randomized algorithm that approximates the diameter within an additive error of two in $\widetilde O(n^{2-1/14})$ expected time.

For exact diameter computation, Chan, Chang, Gao, Kisfaludi-Bak, Le, and Zheng~\cite{ChanEtAl2025} obtained the first truly subquadratic-time algorithms for computing the exact diameter and all eccentricities of unit-disk graphs. Their Las Vegas randomized algorithms run in $O^*(n^{2-1/18})$ and $O^*(n^{2-1/20})$ expected time, respectively, where $O^*(\cdot)$ suppresses $n^{o(1)}$ factors.  They explicitly posed as an open question whether the exact diameter of arbitrary disk graphs can be computed in truly subquadratic time. In this paper, we answer this question affirmatively.

\subsection{Our contribution}

We prove the following result, where the input is the geometric representation of the graph.

\begin{theorem}\label{thm:main}
Given $n\geq1$ closed planar disks with arbitrary nonnegative radii, all eccentricities of their  intersection graph, and hence its exact diameter, can be computed deterministically in $\widetilde O(n^{2-1/104})$ worst-case time.
\end{theorem}

To prove this result, we follow the low-diameter-decomposition and restricted-ball framework of Chan, Chang, Gao, Kisfaludi-Bak, Le, and Zheng~\cite{ChanEtAl2025}, and give deterministic implementations of its geometric union and ordering steps for disks of arbitrary radii. Our algorithm consists of the following four steps.

\medskip
\noindent\textbf{Step 1: Initialization and the small-diameter case.} We begin by fixing a parameter \(\Delta\) and computing single-source shortest paths from a fixed vertex \(z\), which takes \(O(n\log n)\) time. If \(\ecc(z)\leq 8\Delta\), then \(\diam(G)\leq 16\Delta\). In this case, we can compute all eccentricities by growing ordinary neighborhood balls for \(16\Delta\) rounds. Otherwise, every vertex has eccentricity greater than \(4\Delta\), and we move on to partitioning the graph into smaller pieces.

\medskip
\noindent\textbf{Step 2: Partitioning the graph.} We divide the vertex set into connected pieces so that the subgraph induced by each piece has diameter at most \(\Delta\). We choose the partition in such a way that the total number of boundary vertices over all pieces remains small. This decomposition lets us work with smaller parts of the graph while keeping the interactions between different pieces manageable.

\medskip
\noindent\textbf{Step 3: Constructing the target set.} For each vertex \(v\) belonging to a piece \(P\), we define a modified neighborhood ball centered at \(v\). This ball is guaranteed to contain at least one farthest vertex of \(v\). We also derive a recurrence that describes how to obtain these modified balls using the corresponding balls from the previous round. Consequently, the problem of computing eccentricities can be reduced to repeatedly growing the modified neighborhood balls until they contain the required farthest vertices.

\medskip
\noindent\textbf{Step 4: Growing the modified neighborhood ball.} This is the main technical step of the algorithm. Here, we develop geometric data structures that enable us to compute the next modified neighborhood balls for all vertices simultaneously, without spending too much time on each vertex separately.

The main idea is to represent each modified neighborhood ball as a collection of intervals under a common ordering of the vertices. The same representation can also be viewed as a binary string, where a vertex is assigned \(1\) if it belongs to the ball and \(0\) otherwise. Each maximal consecutive run of \(1\)'s then represents an interval. This representation is useful because, according to the recurrence from Step 3, we need to take the union of the previous-round balls centered at a vertex and its neighbors.

We store and organize these intervals using complete binary trees and segment-tree decompositions. Each tree node maintains information about the disks corresponding to its group of vertices. We then use geometric search structures at these nodes to find the disks that intersect a given query disk and identify the previously stored neighborhood information that needs to be combined. This avoids checking every vertex individually and allows us to process all vertices together in each round.

After computing the new neighborhood balls, we carefully reorder the vertices within blocks of the common ordering. This reordering keeps the number of intervals needed to represent the neighborhood balls small, which is essential for making the next round efficient. We then repeat the same procedure using the new ordering and the newly computed neighborhood balls. Finally, we show that \(O(\Delta)\) rounds suffice to recover the eccentricity of every vertex.

The first three steps closely follow the algorithm of Chan, Chang, Gao, Kisfaludi-Bak, Le, and Zheng~\cite{ChanEtAl2025}. 
For unit-disk graphs, they implements these steps with a breadth-first search that exploits unit radii. For arbitrary radii we instead use the deterministic $O(n\log n)$ time single-source shortest-path algorithm of Brewer and Wang~\cite{BrewerWang2025}.

The main novelty of our algorithm lies in Step 4. The key challenge is to compute, for every vertex, its next modified neighborhood ball using the information about the modified neighborhood balls of its neighbors from the previous round. To address this, we develop a geometric data structure based on the following problem: given \(k\) color classes containing a total of \(M\) disks, preprocess them in deterministic $\widetilde O(k^2M)$ time so that, for any query disk, we can report exactly the color classes containing at least one disk that intersects the query disk, in polylogarithmic time.

To solve this geometric problem, we construct a collection of planar subdivisions, one for each rank \(j\). Each subdivision partitions the plane into regions such that, within any region, the \(j\) nearest color classes remain unchanged, and the disk determining the corresponding \(j\)-th nearest color distance is also fixed. We construct these subdivisions using weighted Voronoi diagrams of individual color classes and their pairs and triples. Intuitively, these diagrams identify the locations where the relative order of the color distances changes, allowing us to partition the plane into regions with consistent nearest-color information.

\begin{figure}[tb]
\centering
\begin{tikzpicture}[font=\small, line cap=round, line join=round]
  \tikzset{
    rankghost/.style={draw=gray!38,line width=0.55pt},
    rankactive/.style={draw=black,line width=1.05pt},
    rankdot/.style={circle,fill=black,inner sep=1.35pt},
    ranktitle/.style={font=\small\bfseries,anchor=west}
  }

  \path[use as bounding box] (0,-0.45) rectangle (13.7,8.30);

  \node[ranktitle] at (0.38,8.12) {(a) Splitting the $R$--$B$ edge};
  \begin{scope}[shift={(3.05,5.10)},scale=0.80]
    \begin{scope}
      \clip (-3,-2.30) rectangle (3.1,3.60);
      \draw[rankghost,domain=-3:3,samples=101,smooth,variable=\x]
        plot ({\x},{(5-10*\x-sqrt(10*\x*\x+20*\x+25))/12});
      \draw[rankghost,domain=-3:3,samples=101,smooth,variable=\x]
        plot ({\x},{(5+10*\x-sqrt(10*\x*\x-20*\x+25))/12});
      \draw[draw=red!75!black,fill=red!8,line width=0.75pt]
        (-2,0) circle[radius=0.4];
      \draw[draw=blue!75!black,fill=blue!8,line width=0.75pt]
        (2,0) circle[radius=0.4];
      \draw[draw=green!45!black,fill=green!7,line width=0.75pt]
        (0,2.5) circle[radius=0.9];
      \draw[rankactive] (0,-2.30) -- (0,3.60);
    \end{scope}
    \fill[red!75!black] (-2,0) circle[radius=0.045];
    \fill[blue!75!black] (2,0) circle[radius=0.045];
    \fill[green!45!black] (0,2.5) circle[radius=0.045];
    \node[text=red!75!black,below] at (-2,-0.43) {$R$};
    \node[text=blue!75!black,below] at (2,-0.43) {$B$};
    \node[text=green!45!black,anchor=west] at (0.98,2.5) {$G$};
    \node[rankdot] at (0,0) {};
    \node[anchor=north west,fill=white,inner sep=1pt]
      at (0.10,-0.07) {$o$};
    \node[align=right,anchor=east,fill=white,inner sep=2pt]
      at (-0.20,1.05) {$r=1$\\$\mathcal A_2,\mathcal A_3$};
    \node[align=left,anchor=west,fill=white,inner sep=2pt]
      at (0.20,-1.36) {$r=0$\\$\mathcal A_1,\mathcal A_2$};
  \end{scope}

  \node[anchor=north west,text width=6.0cm,align=left]
    at (7.05,7.90) {%
      On the vertical $R$--$B$ edge, $f_R=f_B$.\\[4pt]
      Below $o$: $f_R=f_B<f_G$, so no color has a smaller value.
      The arc belongs to ranks $1$ and $2$.\\[4pt]
      Above $o$: $f_G<f_R=f_B$, so one color has a smaller value.
      The arc belongs to ranks $2$ and $3$.\\[4pt]
      At $o=(0,0)$:\\[2pt]
      $f_R(o)=f_B(o)=f_G(o)=8/5$.
    };

  \node[ranktitle] at (0.38,2.80) {(b) $\mathcal A_1$};
  \begin{scope}[shift={(2.35,1.15)},scale=0.59]
    \begin{scope}
      \clip (-2.85,-2.20) rectangle (2.85,2.40);
      \draw[rankghost] (0,-2.20) -- (0,2.40);
      \draw[rankghost,domain=-2.85:2.85,samples=101,smooth,variable=\x]
        plot ({\x},{(5-10*\x-sqrt(10*\x*\x+20*\x+25))/12});
      \draw[rankghost,domain=-2.85:2.85,samples=101,smooth,variable=\x]
        plot ({\x},{(5+10*\x-sqrt(10*\x*\x-20*\x+25))/12});
      \draw[rankactive] (0,-2.20) -- (0,0);
      \draw[rankactive,domain=-2.85:0,samples=61,smooth,variable=\x]
        plot ({\x},{(5-10*\x-sqrt(10*\x*\x+20*\x+25))/12});
      \draw[rankactive,domain=0:2.85,samples=61,smooth,variable=\x]
        plot ({\x},{(5+10*\x-sqrt(10*\x*\x-20*\x+25))/12});
    \end{scope}
    \node[rankdot] at (0,0) {};
    \node[text=red!75!black] at (-1.8,-0.25) {$R$};
    \node[text=blue!75!black] at (1.8,-0.25) {$B$};
    \node[text=green!45!black] at (0,1.60) {$G$};
  \end{scope}

  \node[ranktitle] at (4.93,2.80) {(c) $\mathcal A_2$};
  \begin{scope}[shift={(6.90,1.15)},scale=0.59]
    \begin{scope}
      \clip (-2.85,-2.20) rectangle (2.85,2.40);
      \draw[rankactive] (0,-2.20) -- (0,2.40);
      \draw[rankactive,domain=-2.85:2.85,samples=101,smooth,variable=\x]
        plot ({\x},{(5-10*\x-sqrt(10*\x*\x+20*\x+25))/12});
      \draw[rankactive,domain=-2.85:2.85,samples=101,smooth,variable=\x]
        plot ({\x},{(5+10*\x-sqrt(10*\x*\x-20*\x+25))/12});
    \end{scope}
    \node[rankdot] at (0,0) {};
  \end{scope}

  \node[ranktitle] at (9.48,2.80) {(d) $\mathcal A_3$};
  \begin{scope}[shift={(11.45,1.15)},scale=0.59]
    \begin{scope}
      \clip (-2.85,-2.20) rectangle (2.85,2.40);
      \draw[rankghost] (0,-2.20) -- (0,2.40);
      \draw[rankghost,domain=-2.85:2.85,samples=101,smooth,variable=\x]
        plot ({\x},{(5-10*\x-sqrt(10*\x*\x+20*\x+25))/12});
      \draw[rankghost,domain=-2.85:2.85,samples=101,smooth,variable=\x]
        plot ({\x},{(5+10*\x-sqrt(10*\x*\x-20*\x+25))/12});
      \draw[rankactive] (0,0) -- (0,2.40);
      \draw[rankactive,domain=0:2.85,samples=61,smooth,variable=\x]
        plot ({\x},{(5-10*\x-sqrt(10*\x*\x+20*\x+25))/12});
      \draw[rankactive,domain=-2.85:0,samples=61,smooth,variable=\x]
        plot ({\x},{(5+10*\x-sqrt(10*\x*\x-20*\x+25))/12});
    \end{scope}
    \node[rankdot] at (0,0) {};
    \node[text=red!75!black] at (1.8,0.30) {$R$};
    \node[text=blue!75!black] at (-1.8,0.30) {$B$};
    \node[text=green!45!black] at (0,-1.65) {$G$};
  \end{scope}
\end{tikzpicture}
\caption{A tie among three colors causes a split in a two-color edge and changes the corresponding rank assignments. The singleton classes $R,B,G$ consist of disks centered at $(-2,0),(2,0),(0,5/2)$, with radii $2/5,2/5,9/10$, respectively. The corresponding signed distance functions are
$f_R(x,y)=\sqrt{(x+2)^2+y^2}-2/5$,
$f_B(x,y)=\sqrt{(x-2)^2+y^2}-2/5$, and
$f_G(x,y)=\sqrt{x^2+(y-5/2)^2}-9/10$.
The bisector between $R$ and $B$ is $x=0$, the bisector between $R$ and $G$ is
$y=(5-10x-\sqrt{10x^2+20x+25})/12$ and the bisector between $B$ and $G$ is
$y=(5+10x-\sqrt{10x^2-20x+25})/12$.
In figure (b) to (d), the dark arcs represent the subdivision, whereas the light arcs are not shown. Every marked vertex is $o$. There are no one-color edges, since each color class contains only one disk. In (b) and (d), the colored letters indicate which color attains the corresponding first or third distance rank in that region. The auxiliary edges used only for point location are omitted.}
\label{fig:rank-splitting}
\end{figure}
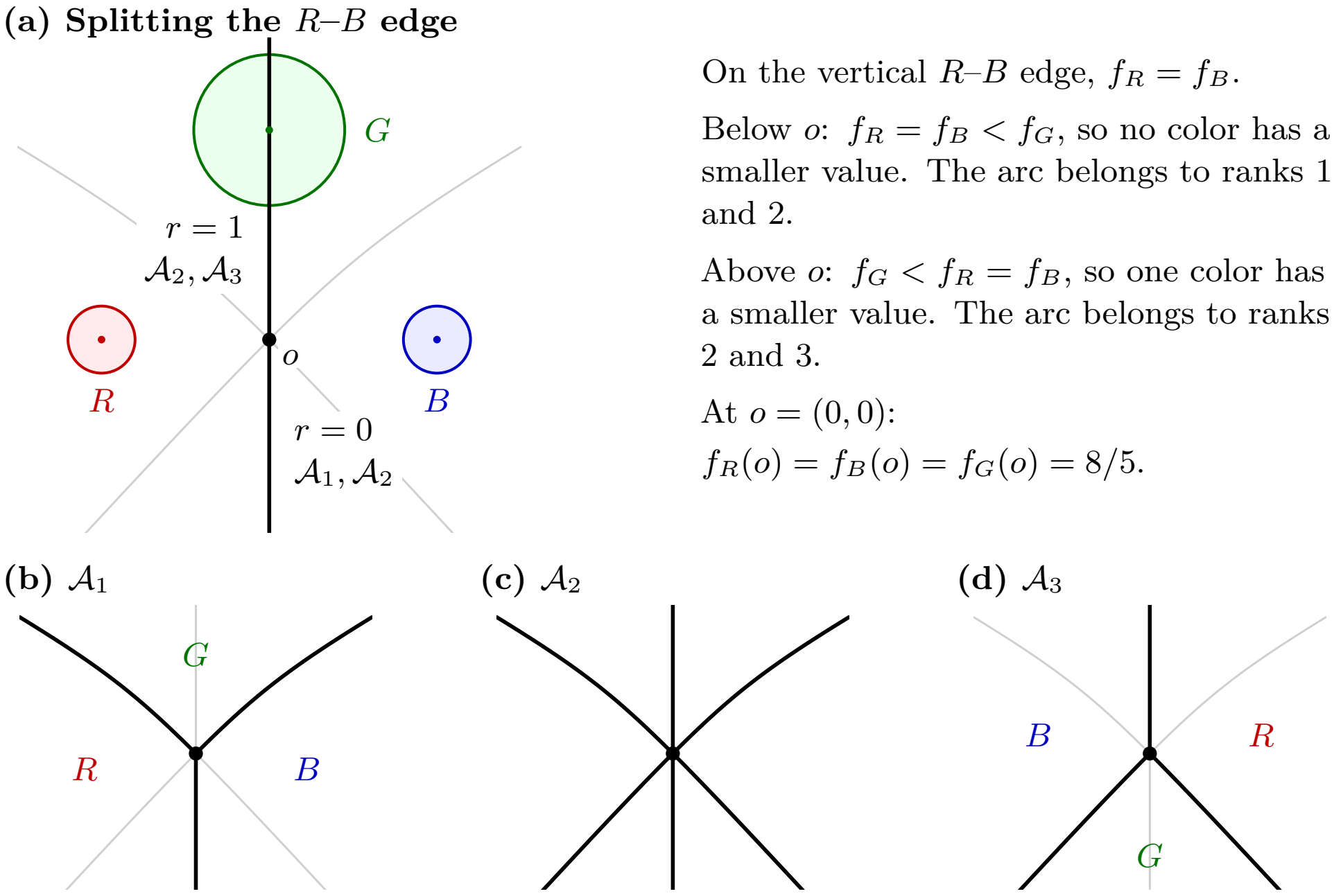

For a query disk with center \(q\) and radius \(R\), we use point-location queries in these subdivisions. The \(j\)-th nearest color distance at \(q\) is at most \(R\) if and only if the query disk intersects at least \(j\) color classes. Thus, using binary search, we find the largest rank \(j\) for which this condition holds. We then locate \(q\) in the corresponding subdivision and retrieve the stored set of the \(j\) nearest color classes. This set is precisely the collection of color classes intersected by the query disk.

\subsection{Organization}

The definitions and previously known tools are introduced in Section~\ref{sec:prelim}. In Section~\ref{sec:ldd}, we describe the construction of the low-diameter decomposition. Section~\ref{sec:structures} deals with exact binary-string identifiers and the colored-disk data structure. The algorithm is presented in Section~\ref{sec:algorithm}, following the order in which its main steps are carried out: the diameter test, boundary distances, target sets, and synchronized ball growth. This section also establishes the interval-union and deterministic reordering lemmas. Section~\ref{sec:time} is devoted to the running-time analysis, which completes the proof of Theorem~\ref{thm:main}. Finally, we conclude the paper in Section~\ref{sec:conclusion}.

\section{Preliminaries}\label{sec:prelim}

For an integer $a\geq 1$, we write $[a]=\{1,\ldots,a\}$.
All logarithms are to base two. We write $\widetilde{O}(f)$
for $O(f\log^{c_1}(n+c_2))$, where $c_1$ and $c_2$ are fixed
positive constants and $n$ is the total input size of the
application. For a standalone data structure, the logarithmic
factors are taken in its input and output parameters. The notation $\widetilde\Theta$ suppresses such factors in both directions.

Ordered dictionaries use deterministic balanced search trees. Distances in $G$ are hop distances, even though geometric queries use weighted Euclidean distances. We retain every disk as a graph vertex, including repeated or contained disks and disks of radius zero.

For an integer $a$, let $N_G^a[v]=\{u\in V:d_G(u,v)\leq a\}$; thus $N_G^a[v]=\varnothing$ when $a<0$. The closed neighborhood is $N_G[v]=N_G^1[v]$, and it includes $v$. We omit the subscript $G$ when the graph is clear. If $G$ is disconnected, we use the convention that every eccentricity and its diameter are $+\infty$.

\subsection{Set systems and distance VC-dimension}

An indexed set system is a pair $(X,\mathcal S)$, where $X$ is a ground set and $\mathcal S=(S_i)_{i\in I}$ is an indexed family of subsets of $X$. Different indices may represent the same subset. For $Y\subseteq X$, the traces on $Y$ are the distinct sets $S_i\cap Y$. A finite set $Y$ is shattered if these traces equal $2^Y$. The VC-dimension is the supremum of the cardinalities of shattered finite subsets, with value $+\infty$ if these cardinalities are unbounded. For an integer $q\geq0$, define the primal shatter function by
$$
\pi_{\mathcal S}(q)=\max_{\substack{Y\subseteq X\\|Y|\leq q}}
  \bigl|\{S_i\cap Y:i\in I\}\bigr|.
$$
The dual system has ground set $I$ and a range $I_x=\{i\in I:x\in S_i\}$ for every $x\in X$. Its shatter function, denoted by $\pi^*_{\mathcal S}(q)$, counts the maximum number of membership patterns that the elements of $X$ induce on at most $q$ indexed ranges. We say that a family of set systems has primal, respectively dual, shatter dimension at most $d$ if the relevant function is at most $C(q+1)^d$ for every $q$, where $C$ is independent of the particular input system. We always use this uniform meaning of a polynomial shatter bound. We use the classical Sauer--Shelah bound in the following form~\cite{Sauer1972,Shelah1972}.

\begin{theorem}[\cite{Sauer1972,Shelah1972}]\label{thm:sauer}
If a set system has VC-dimension at most an integer $d\geq0$, then its traces on any set of at most $q$ elements number at most $\sum_{i=0}^d\binom{q}{i}$. In particular, for fixed $d$ its primal shatter function is $O((q+1)^d)$. The same statement applies to the dual system.
\end{theorem}

To state the distance bound we need the generalized graph-ball system. Its ground set is $U=V\times\mathbb Z$, and its ranges are indexed by $(v,a)\in V\times\mathbb Z$:
$$
\widetilde N_G^a[v]
 =\{(u,b)\in V\times\mathbb Z:d_G(u,v)\leq a+b\}.
$$
The generalized distance VC-dimension of $G$ is the VC-dimension of this system. It is self-dual: the incidence condition $d_G(u,v)\leq a+b$ is unchanged when the pairs $(u,b)$ and $(v,a)$ are exchanged. This explains why the following theorem bounds both primal and dual traces. Chan, Chang, Gao, Kisfaludi-Bak, Le, and Zheng prove the following statement for pseudodisks~\cite[Theorem~2.9]{ChanEtAl2025}. We use its disk-graph specialization.

\begin{theorem}[\cite{ChanEtAl2025}]\label{thm:dgvc4}
The intersection graph of planar pseudodisks has generalized distance VC-dimension at most four. In particular, this holds for planar disk graphs.
\end{theorem}

Fix a target set $R\subseteq V$. Ordinary balls restricted to $R$ are traces of the generalized system on $R\times\{0\}$. Restricting the ground set and the family of ranges cannot increase VC-dimension. Applying Theorem~\ref{thm:sauer} to the generalized system and its dual therefore gives the following consequence, which we will use repeatedly.

\begin{corollary}\label{thm:disk_graph_VCDM_bounded}
Let $G$ be a disk graph, and let $R\subseteq V$ be fixed. The family of all sets $N_G^a[v]\cap R$ has primal and dual shatter functions $O((q+1)^4)$. These bounds hold for any indexed subfamily, with repeated ranges counted separately in the index set. They also hold after adding dummy ground elements belonging to no range.
\end{corollary}

For the last assertion, dummy elements add no new primal traces and at most one dual membership pattern, namely the all-zero pattern. We use the shatter-function conclusion rather than asserting that padding preserves the exact dual VC-dimension. Repeated graph disks and disks of radius zero cause no difficulty either. For this existence argument, increase all radii by the same sufficiently small positive amount: every adjacent pair then overlaps strictly, while the finitely many nonadjacent pairs remain separated. A sufficiently small generic perturbation of the centers and radii preserves all these strict inequalities and removes coincident boundaries. The resulting pseudodisk representation has the same indexed intersection graph, so the distance theorem applies. This argument only transfers a graph property; the algorithm does not find such a perturbation or change its input disks.

\subsection{Orders and interval representations}\label{subsec:intervals}

Let $X$ have $h$ elements and let $\lambda=(x_1,\ldots,x_h)$ be an order of $X$. For integers $1\leq a\leq b\leq h$, the interval $[a,b]_\lambda$ denotes $\{x_a,\ldots,x_b\}$. For $S\subseteq X$, its interval representation $\Rep_\lambda(S)$ is the collection of maximal nonempty intervals contained in $S$. These intervals are disjoint and their union is $S$; the empty set has no intervals. We store an interval by its two integer endpoints. A set with characteristic string $11011101$, for example, has intervals $[1,2]_\lambda$, $[4,6]_\lambda$, and $[8,8]_\lambda$. For a characteristic string $(b_1,\ldots,b_h)$, the number of changes between consecutive bits is $\sum_{j=1}^{h-1}|b_j-b_{j+1}|$. The exact identity
$$
2|\Rep_\lambda(S)|=b_1+b_h+\sum_{j=1}^{h-1}|b_j-b_{j+1}|
$$
relates interval counts to weighted Hamming distances later in the paper.

Low-crossing orders and spanning trees have been studied in range searching~\cite{Welzl1988,ChazelleWelzl1989}. We need an existence bound for orders, rather than a randomized order-construction algorithm. Lemma~2.10 of Chan, Chang, Gao, Kisfaludi-Bak, Le, and Zheng~\cite{ChanEtAl2025} constructs, with high probability, an order with total interval count $\widetilde O(pt/\rho+p\rho^{d-1})$ for a $t$-element ground set, $p$ ranges, dual shatter dimension at most $d$, and $1\leq\rho\leq p$. Choosing $d=4$ and $\rho=\lceil t^{1/4}\rceil$ gives the following consequence.

\begin{lemma}[{\cite[Lemma~2.10]{ChanEtAl2025}}]
\label{lem:randconstofstabbingpath}
Let $(X,\mathcal{S})$ be a set system with $|X|\leq n$ and
$|\mathcal{S}|\leq m$, and suppose that its dual shatter dimension
is at most $d$. Assume that, for any given set $S\in\mathcal{S}$,
all its elements can be enumerated in $T_0(n)$ time, where
$T_0(n)\geq n$. For any parameter $1\leq \rho\leq m$, we can
construct, with high probability, a stabbing path of
$(X,\mathcal{S})$, that is, an ordering $\lambda$ of $X$ satisfying
$$
\sum_{S\in\mathcal{S}}|\operatorname{Rep}_{\lambda}(S)|
=\widetilde{O}\left(\frac{mn}{\rho}+m\rho^{d-1}\right),
$$
in $\widetilde{O}\left(T_0(n)\cdot\rho\right)$ time.
\end{lemma}

From Lemma \ref{lem:randconstofstabbingpath}, we have a randomized procedure producing a stabbing path with positive probability, which ensures that at least one stabbing path must exist. Thus we obtain the following lemma.

\begin{lemma}\label{lem:lowcrossing}
Let $\mathcal S=(S_i)_{i\in[p]}$ be an indexed family on a $t$-element ground set, where $t\geq1$, with dual shatter function $O((q+1)^4)$, and suppose $p\geq\lceil t^{1/4}\rceil$. There exists an order $\lambda$ satisfying
$$
\sum_{i=1}^p|\Rep_\lambda(S_i)|=\widetilde O(pt^{3/4}).
$$
Equal ranges under different indices contribute separately to this sum.
\end{lemma}
\begin{proof}
If $t=1$, every subset of the ground set has at most one interval in
any order, so the conclusion follows. Assume that $t\geq 2$ and put
$\rho=\lceil t^{1/4}\rceil$. By the hypothesis on $p$, we have
$1\leq\rho\leq p$.

Applying Lemma \ref{lem:randconstofstabbingpath} with ground-set
size $n=t$, number of ranges $m=p$, and dual shatter dimension $d=4$, we obtain, with high probability, an ordering $\lambda$ satisfying $\sum_{S\in\cS}|\Rep_\lambda(S)|=\tO\left(\frac{pt}{\rho}+p\rho^{3}\right).$ Since $t^{1/4}\leq\rho\leq t^{1/4}+1\leq 2t^{1/4}$, we obtain $\frac{pt}{\rho}\leq pt^{3/4}$ and $ p\rho^3\leq 8pt^{3/4}.$ Consequently, the constructed ordering satisfies $\sum_{S\in\cS}|\Rep_\lambda(S)|=\tO(pt^{3/4})$ with high probability. In particular, the success probability is
positive, so there exists an ordering satisfying the asserted bound.
We only use this existence conclusion and do not invoke the randomized
construction in our algorithm.

Finally, the family $\cS$ may be indexed: two different indices may
represent the same subset. To apply the sampling argument of the cited
lemma, regard these indices as distinct occurrences, sampled and
counted separately. Repeated occurrences do not increase the number
of distinct dual membership patterns, since the corresponding
membership coordinates are identical. The sampling and crossing-number
argument therefore gives the same bound with $p$ counting occurrences,
as required.
\end{proof}

\subsection{Disk queries and shortest paths}\label{subsec:diskqueries}

Write a disk as $D_i=(c_i,r_i)$, where $c_i\in\mathbb R^2$ and $r_i\geq0$. Its additively weighted distance from a point $q$ is the signed value $\delta_i(q)=\|q-c_i\|-r_i$, where $\|\cdot\|$ is the Euclidean norm. This value may be negative inside the disk. For a query disk $Q=(q,R)$,
$$
D_i\cap Q\ne\varnothing\quad\Longleftrightarrow\quad
\|q-c_i\|\leq r_i+R\quad\Longleftrightarrow\quad\delta_i(q)\leq R.
$$
Thus minimizing signed distance is exactly the primitive needed for disk-intersection queries.

The additively weighted Voronoi cell of a site $D_i$ is the set of points where $\delta_i$ is minimum among the site distances, with boundary ties resolved consistently. Each nonempty closed cell is star-shaped with respect to $c_i$: it contains the segment from $c_i$ to each of its points. Cells may be empty, for example when another disk contains a site disk sufficiently deeply. Empty cells are omitted from a query diagram, but the corresponding graph vertices are retained. The diagram consists of these cells, their boundary arcs, and their vertices; its arcs are constant-degree algebraic curves.

Fortune's construction~\cite{Fortune1986,Fortune1987} (see Section~4 of~\cite{Fortune1987}), together with planar point location~\cite{SarnakTarjan1986}, gives the following standard tool. To match its nonnegative additive-weight convention, let $R_{\max}=\max_i r_i$ and set $w_i=R_{\max}-r_i$. Then $\|q-c_i\|+w_i=\delta_i(q)+R_{\max}$, so the minimizers and the Voronoi diagram are unchanged. We use the construction as a previously established result.

\begin{lemma}[\cite{Fortune1986,Fortune1987}]\label{lem:nearest}
A nonempty family of $m$ planar disks admits a deterministic additively weighted Voronoi diagram of $O(m)$ complexity, constructible in $O(m\log(m+2))$ time and $O(m)$ space. It can be augmented with a nearest-site structure in $\widetilde O(m)$ time and space, with $O(\log(m+2))$ query time. A query point $q$ returns a site attaining $\min_i\delta_i(q)$. Consequently, intersection with a query disk can be decided within the same query bound.
\end{lemma}

We also use the following shortest-path theorem. The reference to the full version includes its explicit handling of disks whose weighted Voronoi cells are empty~\cite[Theorem~4 and the containment case]{BrewerWang2025}.

\begin{theorem}[\cite{BrewerWang2025}]\label{lem:ssspdisc}
Given $m$ planar disks and a source disk, all unweighted graph distances from the source in their intersection graph can be computed deterministically in $O(m\log(m+2))$ time. Unreachable vertices are identified. The algorithm works directly on the geometric input and allows arbitrary radii and containment.
\end{theorem}

The usual assumption of distinct centers in general position can be enforced without testing all disk pairs. To see this, label the disks by $i\in[m]$ and, only within a shortest-path call, use formal parameters $r_i'=r_i+\varepsilon$ and $c_i'=c_i+\varepsilon^2(i,i^2)$ for a positive infinitesimal $\varepsilon$. Every original intersection becomes a strict overlap because the radius increase dominates the center displacement, and every nonintersection remains a nonintersection by its original strict separation. The radii become positive and the centers become distinct. For any three distinct indices, the coefficient of $\varepsilon^4$ in their orientation determinant is the nonzero determinant of the corresponding points $(i,i^2)$, so no three perturbed centers are collinear. Thus the indexed graph, including repeated and zero-radius disks, is unchanged. Constant-degree predicates on these formal parameters are evaluated by their first nonzero coefficients, with the usual further symbolic tie-breaking if needed. This is a justification of the geometric convention inside the cited shortest-path algorithm; the intersection queries elsewhere in this paper still answer for the original disks. We apply Theorem~\ref{lem:ssspdisc} both to the whole graph and to induced subgraphs represented by subsets of the input disks. Each application returns a distance array; it does not enumerate the entire edge set.

\section{Low-diameter decomposition}\label{sec:ldd}\label{subsec:ldd}

Let $G=(V,E)$ be an undirected graph. For a nonempty set $P\subseteq V$
such that the induced subgraph $G[P]$ is connected, the \emph{strong
diameter} of $P$ is
$\diam(G[P])=\max_{u,v\in P}d_{G[P]}(u,v)$, where $d_{G[P]}$ measures
distance using only vertices of $P$. The \emph{boundary} of $P$ is
$\partial P=\{v\in P:\text{there exists }u\in V\setminus P
\text{ with }\{u,v\}\in E\}$. A vertex in $P\setminus\partial P$ is
an \emph{interior vertex} of $P$.

We use a partition $\mathcal P$ of $V$ into nonempty sets, called
\emph{pieces}, such that each $G[P]$ is connected, each piece has strong
diameter at most a prescribed parameter $\Delta$, and
$\sum_{P\in\mathcal P}|\partial P|=O(n\log(n+2)/\Delta)$.
This is the low-diameter decomposition needed below. We impose no
lower bound on the size of an individual piece.

We use the ball-growing construction of Chan, Chang, Gao,
Kisfaludi-Bak, Le, and Zheng~\cite[Appendix~A]{ChanEtAl2025}, omitting
the optional merging step. We give the details of this deterministic
variant to justify both the absence of a minimum-size requirement
and the computation of boundary vertices from a small set of
candidates. Distances within a remaining induced disk graph are
computed using Theorem~\ref{lem:ssspdisc}.

\begin{lemma}\label{lem:ldd}
Let $G$ be a connected intersection graph of $n$ planar disks, and
let $\Delta$ be an integer satisfying
$48\log_2(n+2)\leq\Delta\leq n$. In deterministic
$\tO(n^2/\Delta)$ time, one can construct a partition $\mathcal P$
of $V(G)$ such that every $G[P]$ is connected,
$\diam(G[P])\leq\Delta$, and
$$
 \sum_{P\in\mathcal P}|\partial P|
 =O\left(\frac{n\log(n+2)}{\Delta}\right).
$$
Within the same time bound, one can identify all boundary vertices
and compute their distances to all vertices of $G$.
\end{lemma}
\begin{proof}
Let $L=\lceil\log_2(n+2)\rceil$ and $\phi=24L/\Delta$.
Since $\log_2(n+2)\geq1$, we have
$L\leq2\log_2(n+2)$, and therefore $0<\phi\leq1$.
We fix an ordering of the input vertices so that all the choices made below
are deterministic.

Initially, let $V_1=V(G)$. At iteration $i$, choose the first vertex
$c_i$ from the nonempty set $V_i$, and consider the residual graph
$G_i=G[V_i]$. For every integer $j\geq0$, define
$B_j^{(i)}=\{v\in V_i:d_{G_i}(c_i,v)\leq j\}$.
Let $\ell_i\geq2$ be the smallest integer such that
$|B_{\ell_i}^{(i)}|\leq(1+\phi)|B_{\ell_i-2}^{(i)}|$.
Such an integer exists because these balls eventually become equal to the
connected component of $c_i$ in $G_i$. We then set
$P_i=B_{\ell_i-1}^{(i)}$, remove these vertices by setting
$V_{i+1}=V_i\setminus P_i$, and continue until no vertices remain.
The sets obtained in this way form a partition of $V(G)$.

We first bound the strong diameter of each piece. Let
$q_i=\lfloor(\ell_i-1)/2\rfloor$. By the minimality of $\ell_i$,
the stopping inequality does not hold at any of the even radii
$2,4,\ldots,2q_i$. Since $B_0^{(i)}=\{c_i\}$, we get
$n\geq|B_{2q_i}^{(i)}|\geq(1+\phi)^{q_i}$. This inequality
also holds when $q_i=0$. For $0\leq\phi\leq1$, the concavity of the
logarithm gives $\log_2(1+\phi)\geq\phi$. It follows that
$q_i\leq\log_2 n/\phi$.
Moreover, since $\ell_i-1\leq2q_i+1$, we have
$$
 2(\ell_i-1)
 \leq4q_i+2
 \leq\frac{4\log_2 n}{\phi}+2
 \leq\frac{\Delta}{6}+2
 \leq\Delta.
$$
The last inequality follows from the assumed lower bound on
$\Delta$. Also, every shortest path in $G_i$ from $c_i$ to a vertex of
$P_i$ lies entirely within $P_i$. Thus, $G[P_i]$ is connected, and
any two of its vertices can be joined within $P_i$ through $c_i$ by a
path of length at most $2(\ell_i-1)$. This establishes the required
strong-diameter bound.

For the boundary bound, define
$C_i=B_{\ell_i}^{(i)}\setminus B_{\ell_i-2}^{(i)}$.
The stopping inequality implies $|C_i|
 \leq\phi|B_{\ell_i-2}^{(i)}|
 \leq\phi|P_i|$. Consider an edge with endpoints $u\in P_i$ and $v\in P_j$, where
$i<j$. Both endpoints are still present in $G_i$. Because $v$ is
not removed with $P_i$, its distance from $c_i$ in $G_i$ is at least
$\ell_i$. Since it is adjacent to $u\in B_{\ell_i-1}^{(i)}$,
this distance is exactly $\ell_i$. The distance of $u$ from $c_i$
must then be exactly $\ell_i-1$. Hence both endpoints belong to
$C_i$. Every boundary vertex is an endpoint of such an edge, so
all boundary vertices lie in $C=\bigcup_i C_i$.
Since the pieces are disjoint, their boundaries are also disjoint.
Consequently,
$$
 \sum_{P\in\mathcal P}|\partial P|
 \leq |C|
 \leq\sum_i|C_i|
 \leq\phi\sum_i|P_i|
 =\phi n
 =O\left(\frac{n\log(n+2)}{\Delta}\right).
$$

We next account for the construction time. If there is more than
one piece, every piece has a nonempty boundary because $G$ is
connected. Thus, in all cases,
$|\mathcal P|\leq1+\sum_{P\in\mathcal P}|\partial P|
=\tO(n/\Delta)$, where we use $\Delta\leq n$.
At iteration $i$, one application of Theorem~\ref{lem:ssspdisc} to
the disks indexed by $V_i$ supplies all distances from $c_i$ in
$G_i$ in $O(n\log(n+2))$ time. From these distances we form the
distance layers, find $\ell_i$, and record $P_i$ and $C_i$ in
$O(n)$ additional time. Over all pieces, this takes
$\tO(n^2/\Delta)$ time. A Boolean array indexed by $V(G)$ records
the union $C$ without retaining repeated candidate occurrences.

Finally, we run Theorem~\ref{lem:ssspdisc} in the original graph $G$ for each vertex $u\in C$. For every such vertex, we look at its distance row and compare it with the piece indices of the vertices in the graph. This allows us to check whether $u$ has a neighbor in a different piece. More precisely, $u$ is a boundary vertex if there is some vertex $v$ in another piece with $d_G(u,v)=1$. Since all boundary vertices belong to $C$, this procedure finds every boundary vertex. We store the distance rows of these vertices, as they will be needed later. The number of vertices considered is at most $|C|\leq\phi n=O(n\log(n+2)/\Delta)$. Hence, the total time required for this step is also $\tO(n^2/\Delta)$.
\end{proof}

The same argument also bounds the number of pieces.

\begin{corollary}\label{corr:boundonpieces}
For the partition in Lemma~\ref{lem:ldd},
$|\mathcal P|\leq1+\sum_{P\in\mathcal P}|\partial P|
=\tO(n/\Delta)$. If $|\mathcal P|\geq2$, then
$|\mathcal P|\leq\sum_{P\in\mathcal P}|\partial P|$.
\end{corollary}
\begin{proof}
In a connected graph, every nonempty proper subset of vertices
has an edge to its complement. Thus every piece has a nonempty
boundary when the partition contains at least two pieces. The
remaining case has exactly one piece.
\end{proof}

\section{Data structures and supporting lemmas}\label{sec:structures}

The algorithm will represent many sets on the same ordered ground set. Its geometric queries must return exact representations of unions without writing every membership bit. We first define the identifiers used for these representations, and then construct the geometric data structure that produces them.

\subsection{Exact binary-string identifiers}\label{subsec:identifiers}

Let $h=2^a$ for an integer $a\geq0$. Represent a string in $\{0,1\}^h$ by a complete binary tree of height $a$, whose leaves are its bits in their order. A node of height $b$ represents a substring of length $2^b$. The two possible leaf strings have two fixed identifiers. For an internal node, its key is the triple $(b,u,v)$, where $u$ and $v$ are the identifiers of its left and right substrings. A deterministic dictionary stores one identifier for each key. If the key is already present, we reuse its identifier; otherwise, we assign a new integer identifier and store its two children and height. All pieces, blocks, sets, and geometric structures use this same dictionary.

An identifier refers to the contents and length of a string, rather than to its absolute position or to the update sequence that produced it. The following elementary property is the reason for sharing the dictionary.

\begin{lemma}\label{lem:id_same_iff_strings_are_same}
Two equal-length binary strings have the same canonical root identifier if and only if they are identical. From an internal identifier one can recover its two child identifiers in constant time. Concatenating two strings of the same length requires one dictionary operation. Changing one bit of a length-$h$ string persistently requires $O(\log(h+2))$ dictionary operations.
\end{lemma}
\begin{proof}
At height zero the assertion holds by the definition of the two leaf identifiers. Inductively, two roots of height $b$ have the same identifier exactly when their dictionary keys agree. This happens exactly when the ordered pairs of child identifiers agree, which by induction is equivalent to equality of both halves of the strings. Child identifiers are stored with the parent key. Concatenation looks up that key once. For a bit change, copy the nodes on its root-to-leaf path, using the unchanged sibling identifier at each level. Looking up the resulting keys preserves all previous versions and uses one operation per level.
\end{proof}

The all-zero and all-one identifiers at every height are constructed recursively from equal children. An interval can also be assigned the value one persistently in polylogarithmic time: decompose it into the $O(\log(h+2))$ maximal binary-tree intervals that it contains, set their roots to the appropriate all-one identifiers, and update their ancestors. Here and below, a binary-tree interval, also called a dyadic interval, is the consecutive interval of leaf positions below a node of a complete binary tree. The canonical decomposition consists of its maximal such subintervals. At each tree level at most two decomposition intervals occur, one adjacent to either endpoint, which gives the logarithmic bound.

If $N$ identifiers have been created, each dictionary operation costs $O(\log(N+2))$ worst-case time. All our constructions create only polynomially many identifiers in their input parameters, so these factors are included in the stated $\widetilde O$ bounds. No hashing or probabilistic equality test is used.

\subsection{Colors intersected by a query disk}\label{subsec:colored}

Let $\mathcal D_1,\ldots,\mathcal D_k$ be $k\geq1$ nonempty color
classes containing $M=\sum_{c=1}^k|\mathcal D_c|$ disk occurrences in
total. At a point $x$, the distance to this color is $f_c(x)=\min_{D_i\in\mathcal D_c}\delta_i(x)$. For $j\in[k]$, let $F_j(x)$ be the $j$th smallest of these $k$ values, counting one value per color. Let $C_j(x)$ be the set of the first $j$ colors (ties are resolved by the consistent perturbation described in the proof). The purpose of a rank subdivision $\mathcal A_j$ is to make $C_j$ and an occurrence attaining $F_j$ constant on each open face. The following lemma constructs all these subdivisions and their exact labels.

\begin{lemma}\label{lem:disk_query_for_which_color_classes_are_intersected}
Let $\mathcal D_1,\ldots,\mathcal D_k$ be $k\geq1$ nonempty color
classes containing $M=\sum_{c=1}^k|\mathcal D_c|$ disk occurrences in
total, and let $h$ be the smallest power of two at least $k$.
There is a deterministic data structure with
$\widetilde O(Mk^2)$ preprocessing time and space that answers the
following query in polylogarithmic time. For a closed query disk
$D(q,R)$, it returns the exact identifier of the length-$h$ string
whose $c^{th}$ bit is one precisely when $D(q,R)$ intersects a disk of
$\mathcal D_c$, for $1\leq c\leq k$, and whose remaining bits are zero.
Arbitrary nonnegative radii, tangencies, and repeated disk occurrences
are allowed.
\end{lemma}
\begin{proof}
For a point $x$, let
$$
 f_c(x)=\min_{D_i\in\mathcal D_c}\delta_i(x),\qquad 1\leq c\leq k.
$$
For $1\leq j\leq k$, let $F_j(x)$ be the $j$th smallest value among
$f_1(x),\ldots,f_k(x)$, counted with multiplicity. Where these values
are distinct, let $C_j(x)$ be the set of the $j$ colors with smallest
values. We first describe the construction for an auxiliary family in general position: every nonempty Voronoi cell has nonempty interior, no four site occurrences tie, and every relevant triple tie is an isolated vertex at which three cells meet. Coincident bisector components are excluded.
At the end of the proof, we give a consistent symbolic perturbation
and explain why queries still return the exact pattern for the
original disks.

Our aim is to construct, for each rank $j$, a planar subdivision
$\mathcal A_j$ such that on every open face both $C_j(x)$ and a disk
occurrence attaining $F_j(x)$ are fixed. We construct their boundaries
from small-color Voronoi diagrams. In particular, we never construct
the full planar overlay of these diagrams.

\medskip
\noindent\textbf{Voronoi diagrams and split points.}
We begin by constructing the additively weighted Voronoi diagrams for the union of the occurrences belonging to every set of one, two, or three color classes. We also build point-location structures for the diagrams involving one and two colors. By Lemma~\ref{lem:nearest}, the total complexity of these diagrams is $O(Mk^2)$, and their total construction time is $\widetilde O(Mk^2)$. This follows because each occurrence appears in $1+(k-1)+\binom{k-1}{2}=O(k^2)$ of the diagrams.

Next, consider the diagram corresponding to colors $a$ and $b$. We keep only those edges for which the two incident cells have different colors. Along the interior of each such edge, the two attaining occurrences remain fixed, one from each color, and satisfy $f_a(x)=f_b(x)$. Over all pairs of colors, the total complexity of these retained edges is $O(Mk)$. Their endpoints also contain all the two-color Voronoi vertices. In particular, this includes the points where the attaining occurrence changes even though the two tied colors remain unchanged.

We now consider a vertex in a three-color diagram where the three incident sites have distinct colors $a,b,c$. At such a vertex, we have $f_a=f_b=f_c$. We locate each of these points in the three corresponding two-color diagrams and split the retained edge at that point. These splits account for the additional points lying in the interior of a retained edge where the common value may also be attained by a third color. Each of these points is a vertex of the diagram on the corresponding three colors, since all three occurrences attain the minimum over their respective classes. Thus, each three-color vertex gives rise to at most three splits. When performing these construction queries, the boundary location procedure checks equality with the neighboring arcs in the sweep structure and returns the edge or vertex containing the query point, instead of simply returning an arbitrary incident face. This allows us to find the required edge in logarithmic time. Once all the split points on an edge have been identified, we sort them along that edge. Consequently, the total number of resulting two-color arc pieces is $O(Mk^2)$.

We must also take into account the boundaries of the one-color diagrams. An edge in the diagram for color $a$ separates two occurrences of the same color that attain the minimum. The endpoints of these edges already contain all the one-color Voronoi vertices. We further split the interior of each edge at every point where its common value becomes equal to $f_b$ for some other color $b$. Such a point is a vertex of the two-color diagram on $a,b$, with two attaining occurrences of color $a$ and one of color $b$. Conversely, all the required split points arise from this construction. Initially, there are $O(M)$ edges in the one-color diagrams. After introducing the splits, the total number of pieces becomes $O(Mk)$. We can locate the split points and sort them along the corresponding edges in $\widetilde O(Mk)$ total time, as in the previous case. We also need to split each arc at its vertical tangencies. Since each constant-degree arc requires only a constant number of such cuts, this adds only a constant number of pieces per arc. Any vertical arcs are handled separately as vertical event edges. Thus, these additional subdivisions leave the asymptotic bounds unchanged.

\medskip
\noindent\textbf{Assigning ranks to the arc pieces.}
Let $e$ be an open piece of a retained edge for colors $a,b$, and
write $v(x)=f_a(x)=f_b(x)$ on $e$. Define
$$
 r(e)=|\{c\notin\{a,b\}:f_c(x)<v(x)\}|.
$$
This number is independent of the choice of $x\in e$: it could
change only at a tie with another color, and all these points have
been used to split the edge. The tied colors occupy ranks
$r(e)+1$ and $r(e)+2$. Therefore insert $e$ in precisely
$\mathcal A_{r(e)+1}$ and $\mathcal A_{r(e)+2}$. Figure~\ref{fig:rank-splitting} illustrates this assignment at a three-color tie.

It is essential to compute the initial rank once per original
two-color edge, rather than once per final piece. Choose a point in
the first piece of each original edge and query all $k$ one-color
nearest-site structures there. This determines its $r(e)$ in
$\widetilde O(k)$ time. There are only $O(Mk)$ original edges, so
all initial ranks cost $\widetilde O(Mk^2)$. Process the remaining
split points in their sorted order. At a three-color tie involving
a third color $c$, only that color's contribution to $r(e)$ can
change. Its contributions on the two sides are found by comparing
its locally attaining occurrence with the tied value on the two
one-sided portions of the arc. These are constant-degree algebraic
predicates involving only a constant number of sites. Their
difference, which may be $-1$, $0$, or $1$, updates the rank in
constant time. In particular, a tangential contact does not justify
an automatic increment or decrement.

For an open piece of a one-color edge of color $a$, define its rank
as $1+|\{c\neq a:f_c(x)<f_a(x)\}|$, and insert it only in the
subdivision with that rank. This rank is constant on the piece.
Evaluate all color minima once on each original one-color edge,
at total cost $\widetilde O(Mk)$, and process its sorted split points
by the same one-sided comparisons. This assigns all ranks within
$\widetilde O(Mk^2)$ total time.

\medskip
\noindent\textbf{Why each rank subdivision is planar.}
An assigned two-color arc changes the attaining occurrence at its
two consecutive ranks. An assigned one-color arc changes the
attaining occurrence at its color's single rank. Suppose two such
arcs meet at a point and their corresponding distance values there
are distinct, say $u<v$. Every color tied at $u$ precedes every
color tied at $v$. The ranks occupied by the first tie are therefore
disjoint from those occupied by the second tie, so these arcs do
not meet in any common rank subdivision. If the values agree, the
meeting involves at least three attaining occurrences, unless the
two arcs are portions of the same bisector. Under general position
there are at most three such occurrences. According to whether
they use one, two, or three colors, the meeting is a vertex already
identified in a one-color, two-color, or three-color diagram.
Duplicate copies of the same boundary are identified. Thus every
intersection within one rank subdivision is already an endpoint;
there are no unreported crossings of arc interiors in that
subdivision.

These boundaries are also sufficient. The nearest-color set can
change only when two color minima tie. If this changes $C_j$, the
two colors occupy ranks $j$ and $j+1$, so their arc was inserted in
$\mathcal A_j$. The occurrence attaining $F_j$ can change either
at such a two-color tie involving rank $j$, or at a one-color
Voronoi edge whose color has rank $j$. Both types were inserted.
Consequently, $C_j$ and an attaining occurrence for $F_j$ are fixed
on every open face of $\mathcal A_j$.

Each two-color arc piece is used twice and each one-color arc piece
once. Hence the sum of the numbers of vertices and edges over all
$k$ rank subdivisions is $O(Mk^2)$. Their total number of faces is
also $O(Mk^2)$, including the at most $k$ subdivisions with no edges.

\medskip
\noindent\textbf{Constructing the subdivisions and point location.}
The split arc lists give each subdivision explicitly. We may add
vertical decomposition edges to make its cells and their incidences
easy to construct. From every finite endpoint, extend a vertical
segment upward and downward to the first boundary arc encountered,
or to infinity if there is none. Existing vertical edges are merged
when necessary. Each endpoint creates at most two such segments;
each segment ends at its first encountered arc and creates only
one additional split there. Thus the refinement has $O(N+1)$
cells, edges, and vertices when the original subdivision has $N$
arc pieces. The inserted edges lie inside the original faces and
do not change their labels.

A deterministic vertical sweep maintains the vertical order of
the monotone arcs in a balanced search tree. This order is fixed
within each open slab between consecutive event coordinates,
because there are no crossings of arc interiors. At an endpoint,
the predecessor and successor arcs give the two targets of its
vertical segments. The sweep creates the incident cells and joins
each new cell to its neighbors as the incident arcs are inserted
or deleted. This explicitly constructs the vertical decomposition
and its face adjacency graph in $O((N+1)\log(N+2))$ time.
We include these auxiliary edges in $\mathcal A_j$.
No pair of arcs from distinct rank subdivisions needs to be
compared for intersection.

For completeness, point location uses the same vertical sweep
with persistence~\cite{SarnakTarjan1986}. Store a search-tree version
for every event coordinate, together with the face on each side
of every arc. A query first finds its slab and then locates its
vertical position among the arcs in that slab. Each comparison
with a constant-degree monotone arc takes constant time.
Ordinary path copying uses
$O((N+1)\log(N+2))$ space and preprocessing time, which suffices
here, and each query takes $O(\log(N+2))$ time. A query at an event
coordinate or on an edge uses a consistent infinitesimal direction
and returns an incident face. An empty subdivision has one face
and a constant-time location structure. Summing over the ranks
gives $\widetilde O(Mk^2)$ preprocessing time and space.

\medskip
\noindent\textbf{Labeling the faces.}
Choose one generic reference point (the origin with a fixed infinitesimal displacement suffices), compute its $k$ color minima,
and sort them. Their successive prefixes initialize $C_j$ for
all $j$ using $k$ persistent bit insertions. The same sorted list
identifies the occurrence attaining each $F_j$ at this point.
Locate the point in every $\mathcal A_j$ and start a traversal
of that subdivision's dual graph, whose nodes are faces and
whose edges correspond to pairs of faces sharing a boundary arc.
This dual graph is connected; a path between interior points of
two faces can be chosen to avoid the finitely many vertices and
to cross only edges.

Across a two-color arc at ranks $r+1,r+2$, the attaining
occurrences exchange ranks. For $C_{r+1}$ one color leaves and
the other enters, while $C_{r+2}$ is unchanged because it contains
both. Across a one-color arc, only the attaining occurrence
changes. Crossing an auxiliary vertical edge changes neither
label. Thus crossing one edge changes at most two bits of the
nearest-color set, and these updates cost only polylogarithmic
time and space. Each face stores its attaining occurrence and
the canonical identifier of its length-$h$ nearest-color string.
The shared identifier table is necessary: arbitrary persistent
root pointers alone would not identify equal strings obtained
by different update sequences. The labeling cost is
$\widetilde O(Mk^2)$.

\medskip
\noindent\textbf{Exact queries, including degenerate input.}
We use a single consistent symbolic perturbation of the input
occurrences, shared by every one-color, two-color, and three-color
diagram. This is the simulation-of-simplicity
principle~\cite{EdelsbrunnerMucke1990}. Here is the implementation
detail needed for the claimed deterministic bounds. Number the
two center coordinates and the radius of every labeled occurrence
as parameters $z_1,\ldots,z_{3M}$, and replace
$z_a$ by $z_a+\varepsilon^{B^a}$, for positive infinitesimal
$\varepsilon$. Choose a fixed integer $B$ larger than the maximum
degree in any parameter of the polynomial sign predicates used
in the construction. This maximum is a constant: each site
bisector, vertex, sweep event, arc comparison, and point-location
test involves only a constant number of sites and has bounded
algebraic degree. Tests involving radicals are reduced to their
constant-size polynomial sign tests with the corresponding
branch conditions retained.

For any one such nonzero polynomial, substituting the perturbed
parameters gives monomials with exponents
$\sum_a \alpha_a B^a$, where $0\leq\alpha_a<B$.
Distinct exponent vectors give distinct powers of $\varepsilon$.
The first nonzero coefficient therefore determines the sign.
Only a constant number of parameters and monomials participate
in each predicate, so its sign is evaluated in constant time.
The enormous integers $B^a$ are never written in full: exponents
are represented by their constant-size lists of indices and
digits and compared lexicographically. This perturbation avoids
the nontrivial degeneracy conditions, such as four sites tied at
one point or coincident bisector arcs, while preserving geometric
consistency across all subset diagrams. Structural identities
are recognized as such and duplicate constructions are identified.
For ordinary nearest-site and final rank queries, a secondary
infinitesimal displacement of the query chooses an incident face
when necessary. Construction queries that identify split points
still return the containing edge or vertex, as specified above.
Zero-radius disks remain nonnegative under the perturbation.

It remains to justify that this auxiliary perturbation changes
neither the query answer nor its boundary convention. Denote
perturbed quantities by a superscript $\varepsilon$. At any fixed
original query center $q$, every perturbed occurrence value
$\delta_i^\varepsilon(q)$ tends to $\delta_i(q)$. Finite minima
and finite order statistics are continuous under these limits, so
$f_c^\varepsilon(q)\to f_c(q)$ and
$F_j^\varepsilon(q)\to F_j(q)$. The symbolic comparisons fix the returned occurrence for all sufficiently small positive perturbations. Therefore, if point location in
the perturbed $\mathcal A_j$ returns occurrence $i$, evaluating
the \emph{original} value $\delta_i(q)$ gives exactly $F_j(q)$.
The same conclusion holds for any incident face chosen by the
secondary query displacement.

For a query disk $D(q,R)$, binary search using these original
values finds
$$
 j^*=\max\bigl(\{0\}\cup\{j\in\{1,\ldots,k\}:F_j(q)\leq R\}\bigr).
$$
If $j^*=0$, return the all-zero identifier. Otherwise, return the
identifier stored by point location in $\mathcal A_{j^*}$. To see
why this is the desired pattern, if $j^*<k$ then
$F_{j^*}(q)\leq R<F_{j^*+1}(q)$, which gives a strict gap between
the selected and unselected original color values. A sufficiently
small perturbation cannot move a color across this gap. Hence
the $j^*$ nearest perturbed colors are precisely the colors with
$f_c(q)\leq R$. If $j^*=k$, all colors are selected. In particular,
every original tie at the query radius is included, and repeated
geometric disks in different classes are handled correctly.
The answer is thus exact for the unperturbed disks, including
tangencies. Binary search uses $O(\log(k+2))$ point-location queries,
so its total time is polylogarithmic. All preprocessing bounds
remain $\widetilde O(Mk^2)$.
\end{proof}

\section{Algorithm}\label{sec:algorithm}

Let $\mathcal D=(D_v)_{v\in V}$ be the input family of $n$ planar
disks, and let $G=(V,E)$ be its intersection graph. All graph
distances are measured in $G$ unless another graph is specified.
The case $n=1$ has eccentricity and diameter zero and is handled
directly. We use an integer parameter $\Delta$ satisfying
$48\log_2(n+2)\leq\Delta\leq n$; its final value is chosen in the
running-time analysis. The bounded input sizes for which these
parameter conditions are unavailable can be handled by running
Theorem~\ref{lem:ssspdisc} from every vertex.

\medskip
\noindent\textbf{Step 1: Initialization and the small-diameter case.}
Run the single-source shortest-path algorithm of
Theorem~\ref{lem:ssspdisc} from a fixed vertex $z\in V$.
If some vertex is unreachable, then $G$ is disconnected. Under
the convention that distances between different components are
infinite, all eccentricities and the diameter are infinite, and
we report these values. Henceforth assume that $G$ is connected.
The same distance row gives $\ecc(z)$.

If $\ecc(z)\leq8\Delta$, then the triangle inequality gives
$d_G(u,v)\leq d_G(u,z)+d_G(z,v)\leq2\ecc(z)$ for all $u,v\in V$.
Consequently, $\diam(G)\leq16\Delta$. We handle this case by
growing ordinary graph balls. For every $v\in V$, initialize
$C_0(v)=\{v\}$ and compute
$C_\ell(v)=\bigcup_{u\in N_G[v]}C_{\ell-1}(u)$ for
$\ell=1,\ldots,16\Delta$. Induction gives
$C_\ell(v)=N_G^\ell[v]$. We implement each round by the
whole-graph version of Lemma~\ref{lem:detgrowth}, using the single
piece $V$, the target set $V$, and no boundary vertices. This procedure
maintains all balls exactly in a common ordering. 
The initial singleton balls have $n$ intervals in total.

For each vertex $v$, record the first radius $\ell$ for which
$|C_\ell(v)|=n$; this radius is $\ecc(v)$. Continue maintaining
every ball throughout the computation, since it is used to update
the balls of its neighbors. Every ball covers $V$ by round
$16\Delta$, so this branch computes all eccentricities and their
maximum, the diameter. For the remaining steps, assume $\ecc(z)>8\Delta$. For every
$v\in V$, the triangle inequality implies
$\ecc(z)\leq d_G(z,v)+\ecc(v)\leq2\ecc(v)$, and therefore
$\ecc(v)>4\Delta$. We will use this lower bound when choosing
the target sets and initial radii.

\medskip
\noindent\textbf{Step 2: Partitioning the graph.}
Apply Lemma~\ref{lem:ldd} to obtain a partition $\mathcal P$ into
pieces of strong diameter at most $\Delta$. The lemma also
identifies every boundary and provides the distances from every
boundary vertex to all vertices of $G$. We retain these distance
rows; no further shortest-path computations are needed for
boundary vertices. The total boundary size is
$O(n\log(n+2)/\Delta)$, and the total construction time is
$\tO(n^2/\Delta)$. The partition contains at least two pieces: otherwise
$\diam(G)\leq\Delta$, contrary to $\ecc(z)>8\Delta$.
Since $G$ is connected, every piece has a nonempty boundary.
Corollary~\ref{corr:boundonpieces} also gives
$|\mathcal P|=\tO(n/\Delta)$.

\medskip
\noindent\textbf{Step 3: Constructing the target sets.}
For each piece $P\in\mathcal P$, choose its first boundary vertex
$s_P$ in a fixed ordering of $V$, and let $e_P=\ecc(s_P)$.
Its stored distance row determines $e_P$ exactly. The preceding
step gives $e_P>4\Delta$. Following the target-set approach of
Chan, Chang, Gao, Kisfaludi-Bak, Le, and
Zheng~\cite{ChanEtAl2025}, define
$$
 R_P=\{x\in V:d_G(s_P,x)\geq e_P-2\Delta\}
     =V\setminus N_G^{e_P-2\Delta-1}[s_P].
$$
The equality uses the fact that graph distances and $\Delta$ are
integers. The set $R_P$ is nonempty, since it contains every
farthest vertex from $s_P$. The following elementary distance
argument records the thresholds needed for our choice of radii.

\begin{lemma}\label{lem:targets}
For every piece $P\in\mathcal P$ and every $v\in P$,
$e_P-\Delta\leq\ecc(v)\leq e_P+\Delta$.
Moreover, every farthest vertex from $v$ belongs to $R_P$.
\end{lemma}
\begin{proof}
The strong-diameter bound implies $d_G(s_P,v)\leq\Delta$.
The triangle inequality gives
$e_P\leq d_G(s_P,v)+\ecc(v)$ and
$\ecc(v)\leq d_G(s_P,v)+e_P$, proving the eccentricity bounds.
Now let $x$ be a farthest vertex from $v$. Then
$$
 d_G(s_P,x)
 \geq d_G(v,x)-d_G(s_P,v)
 \geq(e_P-\Delta)-\Delta
 =e_P-2\Delta.
$$
Thus $x\in R_P$.
\end{proof}

For an integer $r\geq0$, define the \emph{modified graph ball}
of $v\in P$ by $B_P^r(v)=N_G^r[v]\cap R_P$. This definition
uses distances in the entire graph, even though its center lies
in $P$. By Lemma~\ref{lem:targets},
$$
 \ecc(v)=\min\{r\in\mathbb Z_{\geq0}:B_P^r(v)=R_P\}.
$$
Indeed, $R_P$ contains a vertex at distance $\ecc(v)$ from $v$,
and every vertex in $R_P$ is at distance at most $\ecc(v)$.
Thus it is enough to determine when the modified ball first
covers its target set.

A scan of the distance row of $s_P$ constructs $R_P$ and its
cardinality in $O(n)$ time. Store $R_P$ as a membership array
indexed by $V$. Since $|\mathcal P|=\tO(n/\Delta)$, constructing
all target sets and their cardinalities takes
$\tO(n^2/\Delta)$ time.

\medskip
\noindent\textbf{Step 4: Growing the modified neighborhood balls.}
We synchronize the pieces by a round index $\ell$, allowing their
actual radii to differ. For $P\in\mathcal P$, set
$r_{P,\ell}=e_P-3\Delta-1+\ell$ for
$\ell=0,1,\ldots,4\Delta+1$.
Since $e_P>4\Delta$ and all parameters are integers,
$r_{P,0}\geq\Delta\geq0$. The next lemma explains why these
rounds suffice and how an interior vertex is updated from the
previous round.

\begin{lemma}\label{lem:modified}
For every $P\in\mathcal P$ and $v\in P$,
$B_P^{r_{P,0}}(v)=\emptyset$ and
$B_P^{r_{P,4\Delta+1}}(v)=R_P$.
For every interior vertex $v\in P\setminus\partial P$ and every
$\ell\in\{1,\ldots,4\Delta+1\}$,
\begin{equation}\label{rec:modifiedball}
 \hfill
 B_P^{r_{P,\ell}}(v)
 =\bigcup_{u\in N_G[v]} B_P^{r_{P,\ell-1}}(u).
 \hfill
\end{equation}
\end{lemma}
\begin{proof}
Let $x\in R_P$. Since $d_G(s_P,v)\leq\Delta$,
$d_G(v,x)\geq d_G(s_P,x)-d_G(s_P,v)
\geq e_P-3\Delta>r_{P,0}$.
Therefore the initial modified ball is empty. Conversely,
$d_G(v,x)\leq d_G(v,s_P)+d_G(s_P,x)\leq\Delta+e_P
=r_{P,4\Delta+1}$, so the final modified ball contains every
vertex of $R_P$.

For the recurrence, recall that for every integer $r\geq1$,
$N_G^r[v]=\bigcup_{u\in N_G[v]}N_G^{r-1}[u]$.
Intersecting both sides with $R_P$ distributes over the union.
If $v$ is an interior vertex, then $N_G[v]\subseteq P$, so all
sets in that union have the same target $R_P$ and the same
piece-specific radius. Finally,
$r_{P,\ell}-1=r_{P,\ell-1}$, which proves
Equation~\ref{rec:modifiedball}.
\end{proof}

At a boundary vertex, Equation~\ref{rec:modifiedball} would
involve neighbors in other pieces, whose target sets and radii
may differ. Instead, we obtain its modified ball directly from
the stored distances. We preprocess these updates once. For
each $v\in\partial P$, scan its distance row, retain the pairs
$(d_G(v,x),x)$ with $x\in R_P$, and sort them by their integer
distance. Store the resulting nonempty groups by distance.
The total preprocessing time is
$\tO(n\sum_{P\in\mathcal P}|\partial P|)=\tO(n^2/\Delta)$.
During round $\ell$, the group at distance $r_{P,\ell}$ consists
exactly of the vertices entering $B_P^{r_{P,\ell}}(v)$.
Each boundary--target pair is inserted at most once over all
rounds. In particular, these updates do not require a new scan
of an entire distance row at every round.

All updates in a round use the sets from the preceding round.
We first compute the new sets of the interior vertices using
Equation~\ref{rec:modifiedball}. We then update the boundary
sets from their distance groups. When representations are
changed to a new common order, we retain the inverse order so
that each subsequently inserted vertex can be located in its
current position.

After each round, compare the cardinality of each modified ball
with $|R_P|$. Because $B_P^{r_{P,\ell}}(v)\subseteq R_P$, equality
of these cardinalities is equivalent to equality of the sets.
At the first such round, record
$\ecc(v)=r_{P,\ell}$. Lemma~\ref{lem:modified} ensures that every
vertex reaches this condition. We continue maintaining its set
after recording its eccentricity so that it remains available
to the updates of its neighbors. Once all eccentricities have
been obtained, their maximum is $\diam(G)$.

It remains to evaluate the unions in
Equation~\ref{rec:modifiedball} efficiently. Listing all
neighbors can require quadratic work even in one round, since
a disk graph may have quadratically many edges. Explicitly
copying the sets contributed by those neighbors can require
still more work. We therefore represent all modified balls by
intervals in one common order and compute the required unions
through geometric queries on their associated disks. The next
part of the algorithm defines these representations and
constructs the exact binary-string identifiers used by the
queries. It then gives the deterministic reordering procedure
that keeps the total number of intervals small.

\subsection{Representing the balls in a common order}\label{subsec:commonorder}

\noindent\textbf{Step 4.1: Binary strings and intervals.}
Let $H$ be the smallest power of two at least $n$, so $n\leq H<2n$. Add $H-n$ dummy elements that belong to none of the represented sets. Maintain an order $\lambda=(x_1,\ldots,x_H)$ of the real and dummy elements, together with its inverse. For a represented set $S$, its characteristic string has bit $b_i=1$ if $x_i\in S$ and bit $b_i=0$ otherwise. Thus the intervals in $\Rep_\lambda(S)$ are exactly the maximal runs of ones in this string. We use two block lengths $s$ and $t$, both powers of two, with $s\leq t\leq H$. Consecutive blocks of length $s$ are used for geometric union queries. Consecutive blocks of length $t$ are used to construct a new order. Since the lengths are powers of two, every large block is a union of small blocks. Each represented set has an exact identifier, as defined in Section~\ref{subsec:identifiers}, for its restriction to every small block. These identifiers describe the next balls before their intervals have been explicitly written.

The two representations have different purposes. The explicit intervals of the current balls are the input to the geometric union operation. The binary-string identifiers are its output. We then use these identifiers to compute a new order and to report the next interval lists. This order is common to all pieces, even though their target sets and graph radii differ.

\subsection{Computing unions of intervals carried by disks}\label{subsec:unions}

\noindent\textbf{Step 4.2: Computing the next small-block identifiers.}
An interval record consists of a disk and an interval in the common order. A disk can carry several records. A query disk selects all records whose disks intersect it; the desired answer is the union of their intervals. The next lemma gives the identifiers of this union on every small block. It is independent of any graph or VC-dimension assumption.

\begin{lemma}\label{lem:interval-union}
Let $H$ and $s$ be powers of two with $s\leq H$. Suppose $K\geq0$ records $(D_i,I_i)$ are given, where $D_i$ is a closed planar disk and $I_i$ is a nonempty integer interval in $[H]$. Let $Q_1,\ldots,Q_{H/s}$ be the consecutive blocks of length $s$, and let $p\geq1$ query disks be given. For every query disk $D$, define
$$
U(D)=\bigcup_{i:D_i\cap D\ne\varnothing} I_i.
$$
The exact length-$s$ binary-string identifiers of $U(D)\cap Q_j$ for every query disk and every block can be computed deterministically in
$$
\widetilde O(Ks^2+pH/s)
$$
time and space. Positions within each block are numbered from left to right. The identifiers use the common dictionary of Lemma~\ref{lem:id_same_iff_strings_are_same}.
\end{lemma}
\begin{proof}
Every interval consists of a consecutive range of fully contained small blocks, together with partial fragments in at most two other blocks. If it lies in one block, it has just one partial fragment unless it equals that block. We process these two contributions separately. Let $m_Q$ be the number of partial interval records assigned to a block $Q$. Then $\sum_Qm_Q\leq2K$.

\medskip
\noindent\textbf{Fully contained blocks.}
Construct a complete segment tree $\Lambda$ whose leaves are the $H/s$ small blocks. Each node represents a consecutive range of block indices. Decompose the fully contained block range of every record into its maximal tree-node ranges, and store a copy of its disk at each such node. There are $O(\log(H+2))$ copies per record. At each nonempty node construct the weighted nearest-site structure of Lemma~\ref{lem:nearest}. The total preprocessing cost is $\widetilde O(K+H/s)$.

For a query disk $D=(q,R)$ and a block $Q$, query the structures on the path from the leaf of $Q$ to the root of $\Lambda$. The answer is positive if one of the returned weighted distances is at most $R$. In that case a selected record contains all of $Q$, so its output identifier is the all-one identifier of length $s$.

Conversely, if a selected record fully contains $Q$, exactly one node of its canonical decomposition lies on this root-to-leaf path. The disk stored there intersects $D$, and the corresponding minimum weighted distance is at most $R$. Thus the test succeeds exactly when a selected input interval fully contains the block. It takes polylogarithmic time. If the test fails, the answer on $Q$ is determined entirely by its partial fragments.

\medskip
\noindent\textbf{Partial fragments and node colors.}
Fix a block $Q$ with $m_Q>0$. Construct a complete binary tree $T_Q$ on its $s$ positions. For a node $\nu$, let $J_\nu$ be its dyadic interval of positions. Decompose every partial fragment $I_i\cap Q$ into the maximal intervals $J_\nu$ contained in it. Store an occurrence of $D_i$ at each corresponding node. A node with at least one stored occurrence defines a color class, consisting of precisely those occurrences. Hence a query disk selects that node's color if and only if it intersects a disk carrying a fragment whose decomposition uses that node.

Let $k_Q$ be the number of nonempty node colors and $M_Q$ their total number of disk occurrences. The tree has $2s-1$ nodes and each fragment has $O(\log(s+2))$ decomposition nodes, so
$$
k_Q\leq2s-1,\qquad M_Q=O(m_Q\log(s+2)).
$$
Number the nonempty colors and store the tree node corresponding to each color. The same disk may occur in several node colors; Lemma~\ref{lem:disk_query_for_which_color_classes_are_intersected} explicitly allows this.

Construct the color-rank subdivisions from that lemma. For the present block, denote them by $\mathcal A_j^Q$ and denote their nearest-color sets by $C_j^Q$. A query determines the rank containing precisely the colors whose disk classes it intersects. To obtain the union of their dyadic intervals directly, we augment the face labels during the construction.

\medskip
\noindent\textbf{Labels for unions of selected node intervals.}
We maintain a persistent state tree with the same shape as $T_Q$. At a node $\nu$, the state stores a bit $a_\nu$, two child-state pointers when $\nu$ is internal, and a canonical coverage identifier $b_\nu$. The bit $a_\nu$ is one exactly when the color corresponding to $\nu$ is selected; it is always zero at nodes without a color. If $a_\nu=1$, set $b_\nu$ to the all-one identifier of length $|J_\nu|$. If $a_\nu=0$ at a leaf, use the zero-bit identifier. Otherwise concatenate the coverage identifiers of the two children canonically. Induction shows that $b_\nu$ represents the union of the selected node intervals in the subtree of $\nu$.

The state and its coverage identifier serve different purposes. A selected ancestor may make every covered bit equal to one, but its descendants' selection bits and state pointers are still retained. Changing a descendant updates its state even if the ancestor's coverage identifier remains unchanged. Two different states can cover the same positions, so state nodes are never identified merely because their coverage identifiers agree. The global canonical dictionary is used for the coverage strings; the state records use ordinary persistence.

Changing the selection bit of one node copies only its path to the root and recomputes the coverage identifiers on that path. This takes polylogarithmic time and space. Initialize the all-unselected state once. At the reference point used to label the rank subdivisions, insert the node colors in their sorted distance order. The resulting successive persistent versions initialize every rank. This takes $O(s)$ initial state records and $k_Q$ node-selection updates, rather than initializing a separate size-$s$ tree for every face.

Traverse the dual graph of each rank subdivision as in the proof of Lemma~\ref{lem:disk_query_for_which_color_classes_are_intersected}. Across an edge, at most two colors enter or leave the selected prefix. Update those node-selection bits and store the new state root and its coverage identifier at the adjacent face. Edges that change only an attaining disk, or that arise from the auxiliary vertical decomposition, preserve the selected colors and require no coverage change. Every face is therefore labeled with the identifier of $\bigcup_{c\in C_j^Q}J_{\nu(c)}$, where $\nu(c)$ is the node defining color $c$.

\medskip
\noindent\textbf{Answering a block query.}
If the full-block test fails and $m_Q=0$, return the all-zero identifier. Otherwise use the rank search of Lemma~\ref{lem:disk_query_for_which_color_classes_are_intersected}. If no color is intersected, again return the all-zero identifier. In every other case, return the coverage identifier of the located face at the selected rank.

To prove correctness, a selected partial fragment contributes every node in its canonical decomposition, because its disk intersects the query disk. Conversely, every selected node color has an intersected disk occurrence arising from a partial fragment that contains that node's interval. Thus the union of the selected node intervals equals exactly the union of selected partial fragments. Together with the full-block test, this is $U(D)\cap Q$. Original weighted-distance comparisons are used by the rank search, so equality and tangencies are included correctly.

\medskip
\noindent\textbf{Running time.}
For a block with $m_Q>0$, the rank subdivisions and their original labels require $\widetilde O(M_Qk_Q^2)$ time and space. The coverage augmentation adds polylogarithmic work per face, along with $O(s)$ initial state records. Hence its total is $\widetilde O(m_Qs^2)$. Summing over the blocks and using $\sum_Qm_Q\leq2K$ gives $\widetilde O(Ks^2)$. The full-block structures add $\widetilde O(K+H/s)$, which is absorbed because $s\geq1$ and $p\geq1$.

Each query--block pair uses polylogarithmic time, including the binary search over at most $2s-1$ ranks. There are $pH/s$ pairs, and this is also the number of identifiers written. The total bound is therefore $\widetilde O(Ks^2+pH/s)$. If $K=0$, all answers are zero identifiers and the same bound follows directly.
\end{proof}

\subsection{Deterministic construction of the new order}\label{subsec:reordering}

\noindent\textbf{Step 4.3: Reordering within large blocks.}
The geometric step returns exact binary-string identifiers for all next sets on the small blocks. We now turn these identifiers into a new common order with few intervals. The positions are rearranged independently inside consecutive large blocks of length $t$; their containing large blocks stay in the same order. This preserves the identity of the large blocks throughout the algorithm.

The following lemma separates the combinatorial requirements from the graph application. Its primal shatter bound controls the cost of computing edge weights, while its dual shatter bound controls the quality of the final order.

\begin{lemma}\label{lem:reordering}
Let $s,t,H$ be powers of two with $s\leq t\leq H$, and let $\mathcal F=(S_1,\ldots,S_p)$ be an indexed family of subsets of an ordered $H$-element ground set. Suppose $p\geq\lceil t^{1/4}\rceil$, the dual shatter function is $O((q+1)^4)$, and the primal shatter function is at most $C(q+1)^d$ for fixed constants $C$ and $d>2$. Suppose the restrictions of every $S_i$ to all consecutive length-$s$ blocks are given by exact binary-string identifiers.

One can deterministically construct an order $\lambda$ that permutes elements only within consecutive length-$t$ blocks, and explicitly report every $\Rep_\lambda(S_i)$, with
$$
K'=\sum_{i=1}^p|\Rep_\lambda(S_i)|
   =\widetilde O(pH/t^{1/4}).
$$
The construction takes
$$
\widetilde O\left(pH/s+H\min\{t^{d-1},tp^{1-2/d}\}+K'\right)
$$
time and space.
\end{lemma}
\begin{proof}
Fix a large block $B$ with $t$ positions in the current order. For each indexed set, concatenate its $t/s$ consecutive small-block identifiers by repeatedly combining adjacent equal-length strings. Lemma~\ref{lem:id_same_iff_strings_are_same} gives the root identifier of its full length-$t$ restriction. Group equal roots using a deterministic dictionary. Let $\mathcal T_B$ be the family of distinct restrictions, let $\mu_B(A)$ be the number of indexed sets with restriction $A\in\mathcal T_B$, and store their index list. Then $\sum_{A\in\mathcal T_B}\mu_B(A)=p$. Over all $H/t$ large blocks, concatenation and grouping take $\widetilde O(pH/s)$ time. They do not expand a restriction into its individual bits.

\medskip
\noindent\textbf{The complete graph and its edge weights.}
For positions $x,y\in B$, define
$$
w_B(x,y)=\sum_{A\in\mathcal T_B}\mu_B(A)
 |\mathbf1_A(x)-\mathbf1_A(y)|
 =\sum_{i=1}^p|\mathbf1_{S_i}(x)-\mathbf1_{S_i}(y)|,
$$
where $\mathbf1_S(x)$ is one if $x\in S$ and zero otherwise. This is the number of indexed sets that contain exactly one of the two positions. It is a weighted Hamming pseudometric: it is symmetric and nonnegative and satisfies the triangle inequality, but distinct positions may have distance zero. The auxiliary graph is the complete graph with vertex set $B$ and these edge weights. In particular, its vertices are ground-set positions, rather than the sets or their binary-string identifiers.

\medskip
\noindent\textbf{Computing the weights from compressed restrictions.}
Use the complete binary tree on the current positions of $B$. At a level with interval length $a\in\{t,t/2,\ldots,1\}$, consider every ordered pair $(U,W)$ of its node intervals. For that pair, create a dictionary $\mathcal H_{U,W}$ whose keys are ordered pairs of restriction identifiers. The value of key $(u,v)$ is
$$
\eta_{U,W}(u,v)=
\sum_{\substack{A\in\mathcal T_B:\\
 \operatorname{id}(A|_U)=u,\ \operatorname{id}(A|_W)=v}}
\mu_B(A).
$$
Here $A|_U$ denotes the characteristic string restricted to the positions in $U$, in their current order. An absent key has value zero.

At the root, $U=W=B$, and the entries are $(u,u)$ with value $\mu_B(A)$, one for each distinct restriction. To refine an entry, obtain the two child identifiers $u_0,u_1$ and $v_0,v_1$ from its stored records. It contributes its value to the four keys $(u_\alpha,v_\beta)$ in the corresponding child dictionaries, for $\alpha,\beta\in\{0,1\}$. Sort the contributions deterministically and add the values of equal keys. Also store, at every resulting child entry, links back to the parent entries that contributed to it. Every parent entry produces exactly four contributions and four links.

At the leaves, the keys are pairs of bits. Consequently, for every $x,y\in B$,
$$
w_B(x,y)=\eta_{\{x\},\{y\}}(0,1)
                  +\eta_{\{x\},\{y\}}(1,0).
$$
Thus all edge weights are obtained exactly, including the multiplicities of repeated restrictions.

We bound the number of dictionary entries. For intervals of length $a$, there are $(t/a)^2$ ordered interval pairs. Distinct keys for a fixed pair correspond to distinct restrictions to $U\cup W$, which has at most $2a$ positions. Each dictionary therefore has at most $\min\{p,C'(a+1)^d\}$ entries for a fixed constant $C'$. Since $a\geq1$, the total is
$$
O\left(\sum_{a=t,t/2,\ldots,1}(t/a)^2\min\{p,a^d\}\right)
 =O\left(\min\{t^d,t^2p^{1-2/d}\}\right).
$$
For clarity, the first bound follows by using $a^d$ at every level and summing $t^2a^{d-2}$. For the second, split the levels at $a=p^{1/d}$: use $p$ above the split and $a^d$ below it. Both geometric sums are $O(t^2p^{1-2/d})$, because $d>2$. The conclusion remains valid if the split lies outside the range of levels. Sorting, dictionary operations, and back-links add only logarithmic factors. Over all large blocks, this gives total cost $\widetilde O(H\min\{t^{d-1},tp^{1-2/d}\})$.

\medskip
\noindent\textbf{Obtaining the order from a minimum spanning tree.}
Compute a minimum spanning tree $T_B$ of the complete weighted graph using a deterministic dense implementation of Prim's algorithm~\cite{Prim1957}. Its time is $O(t^2)$ for one block. Choose the first position as the root, break all choices by the original position indices, and traverse the tree depth first. List each position at its first visit, obtaining $\lambda_B=(x_1,\ldots,x_t)$.

The depth-first walk traverses each tree edge twice. Shortcutting between consecutive first visits cannot increase its weight, because $w_B$ satisfies the triangle inequality. Hence
$$
\sum_{j=1}^{t-1}w_B(x_j,x_{j+1})\leq2w(T_B),
$$
where $w(T_B)$ is the sum of its edge weights. This argument is valid for a pseudometric, including zero-weight edges.

The restrictions to $B$ inherit the dual shatter bound. By Lemma~\ref{lem:lowcrossing}, some order of $B$ has total interval count $\widetilde O(pt^{3/4})$. Its spanning path has weight at most twice that count, since each interval creates at most two membership changes. A minimum spanning tree has weight no larger than this path. Therefore the deterministic order $\lambda_B$ also has total consecutive weight $\widetilde O(pt^{3/4})$. By the interval identity in Section~\ref{subsec:intervals},
$$
\sum_{i=1}^p|\Rep_{\lambda_B}(S_i\cap B)|
 \leq p+\frac12\sum_{j=1}^{t-1}w_B(x_j,x_{j+1})
 =\widetilde O(pt^{3/4}).
$$
Concatenate the large-block orders and merge adjacent intervals across their boundaries. The resulting total interval count is at most $\widetilde O((H/t)pt^{3/4})=\widetilde O(pH/t^{1/4})$. The comparison order is used only in this analysis. Every operation that constructs $T_B$ and $\lambda_B$ is deterministic.

\medskip
\noindent\textbf{Reporting the intervals without expanding all strings.}
It remains to construct the promised explicit interval lists. For each consecutive pair $x,y$ in a new block order, start at the leaf entries $(0,1)$ and $(1,0)$ of $\mathcal H_{\{x\},\{y\}}$, if present, and follow the stored links backward. At each level the pair of ancestor intervals of $x,y$ is unique. Along this fixed sequence of interval pairs, each parent entry contributes to exactly one child entry. Thus two backward branches cannot reach the same parent entry, and each root restriction whose bits differ at $x,y$ is reported exactly once. Every visited entry has at least one such root ancestor, so the number of visited entries is at most a logarithmic factor times the number of reported restrictions. Expanding their stored index lists reports the indexed sets that change at this pair.

For every indexed set, also inspect the first position of each new large-block order by following the appropriate path in its length-$t$ root. This takes $O(\log(t+2))$ time per set--block pair. These initial bits and the reported changes determine all runs of ones in the new order. Process the pairs from left to right, append the interval endpoints to their indexed lists, and merge across adjacent block boundaries when appropriate.

Every change within a block remains an interval endpoint in the global order. The total number of reported indexed changes is therefore at most $2K'$. The first-bit checks, the order itself, and the interval output require $\widetilde O(pH/t+H+K')$ time. The minimum spanning trees require $O(Ht)$ time in total. Since $p\geq1$, $t\geq1$, and $d>2$, we have $\min\{t^{d-1},tp^{1-2/d}\}\geq t$, so this tree time is included in the dictionary bound. Finally $s\leq t$, so the first-bit checks are included in $\widetilde O(pH/s)$. Adding all costs proves the lemma. All stored dictionaries, links, representations, and output lists satisfy the same space bound.
\end{proof}

\subsection{A synchronized growth round}\label{subsec:round}

We now combine the geometric unions and deterministic order construction. At the beginning of a round, every current set is stored as explicit intervals in the common order. After computing the next sets, we change that order once for the entire family. In particular, we do not choose independent orders for the different pieces.

\begin{lemma}\label{lem:detgrowth}
Consider one synchronized round of the modified-ball algorithm in Steps 2--4, with its specified target sets, or one ordinary-ball round in the small-diameter branch of Step 1. Let $H$ be the padded ground-set size, and let $s,t$ be powers of two satisfying $s\leq t^{1/4}$, $t\leq H$, and $n\geq\lceil t^{1/4}\rceil$. Suppose the current sets have $K$ explicit intervals in total. Let $I$ be the number of boundary--target insertions for this round; for the ordinary-ball branch put $I=0$.

All next sets and their interval representations in one new common order can be computed deterministically in
$$
\widetilde O(Ks^2+n^2/s+n^{7/4}t+I)
$$
time. Their total output interval count is $\widetilde O(n^2/t^{1/4})$.
\end{lemma}
\begin{proof}
We first compute the next sets on small blocks in the current order, and then construct the new order.

\medskip
\noindent\textbf{Interior vertices.}
For a piece $P$, let $K_P$ be its total number of current interval records and let $p_P=|P\setminus\partial P|$. Associate each record of a set centered at $u\in P$ with the disk $D_u$. For an interior query vertex $v\in P$, these record disks are selected exactly for $u\in N_G[v]$: disk intersection implements adjacency, and $D_v$ intersects itself. Therefore the union returned by Lemma~\ref{lem:interval-union} is precisely the next modified ball in Equation~\ref{rec:modifiedball}.

Apply that lemma separately to every piece with $p_P>0$, before changing any boundary set. Its cost summed over the pieces is $\widetilde O(Ks^2+n^2/s)$, because $\sum_PK_P\leq K$, $\sum_Pp_P\leq n$, and $H<2n$. Pieces with no interior query are skipped. For the ordinary-ball branch, apply the same procedure once to the whole graph with $p=n$, using its closed-neighborhood recurrence. No boundary processing is needed in that case.

\medskip
\noindent\textbf{Boundary vertices.}
The preprocessed distance groups list exactly the vertices entering each boundary set this round. Insert their current positions, obtained from the inverse order, into a balanced tree of maximal intervals. An insertion and any merge with adjacent intervals take logarithmic time. Since one insertion creates at most one new interval, the updated boundary lists contain at most $K+I$ intervals in total.

Rebuild their small-block identifiers in the current order. For each boundary set, initialize its $H/s$ block identifiers to zero. Assign the all-one identifier to each fully covered block. The intervals of one set are disjoint, so at most $H/s$ full-block assignments occur for that set. Each interval also has at most two partial fragments, which are inserted into their block strings by persistent interval assignments as described after Lemma~\ref{lem:id_same_iff_strings_are_same}. If $b_\partial=\sum_P|\partial P|$, the cost is $\widetilde O(K+I+b_\partial H/s)\subseteq\widetilde O(K+I+n^2/s)$. Identifiers from an earlier order are not reused as descriptions of the current block contents.

Thus, for every vertex, we now have exact identifiers for its next set on all small blocks. The use of old sets for every interior union, followed by direct boundary updates, ensures that all these sets belong to the same next round.

\medskip
\noindent\textbf{Shatter bounds for the combined family.}
Let $\mathcal F_\ell$ be the indexed family of all next sets, one per vertex. In the large-diameter branch, a member centered at $v\in P$ is
$$
B_P^{r_{P,\ell}}(v)
 =N_G^{r_{P,\ell}}[v]\setminus N_G^{e_P-2\Delta-1}[s_P].
$$
It is therefore the difference of two ordinary graph balls, although the second ball can vary with the piece. On any $q$ ground elements, Corollary~\ref{thm:disk_graph_VCDM_bounded} bounds the number of ordinary-ball traces by $O((q+1)^4)$. A difference is determined by two such traces, so the number of distinct traces of $\mathcal F_\ell$ is $O((q+1)^8)$.

For the dual bound, take any $m$ indexed members of $\mathcal F_\ell$. Their membership patterns are determined by membership in the at most $2m$ ordinary balls appearing in these difference expressions. Corollary~\ref{thm:disk_graph_VCDM_bounded} gives only $O((m+1)^4)$ such patterns. Taking the differences cannot increase their number. The dummy elements add at most the all-zero pattern. Hence the combined family has primal shatter exponent eight and dual shatter exponent four, uniformly across all pieces. In the small-diameter branch the sets are ordinary balls, so the same bounds hold as well.

\medskip
\noindent\textbf{Reordering and writing the next sets.}
Apply Lemma~\ref{lem:reordering} with $p=n$ and $d=8$. The weight computation costs at most $\widetilde O(Htn^{3/4})=\widetilde O(n^{7/4}t)$. The identifier-concatenation cost is $\widetilde O(nH/s)=\widetilde O(n^2/s)$, and the resulting interval count is
$$
K'=\widetilde O(nH/t^{1/4})=\widetilde O(n^2/t^{1/4}).
$$
Since $s\leq t^{1/4}$, the time to write these intervals is included in $\widetilde O(n^2/s)$. Updating the common order and its inverse takes $O(H)$ additional time. Finally, summing interval lengths gives the cardinality of every next set in $O(K'+n)$ time; compare it with the size of its target set to record newly determined eccentricities. All these operations are covered by the claimed bound.

Adding the geometric unions, boundary updates, and reordering gives $\widetilde O(Ks^2+n^2/s+n^{7/4}t+I)$ time. Every representation change preserves the exact underlying sets, which proves the lemma.
\end{proof}

\section{Proof of Theorem~\ref{thm:main}}\label{sec:time}

The algorithm in Section~\ref{sec:algorithm} computes exactly the balls specified by its recurrences. The small-diameter branch reaches the full vertex set within $16\Delta$ rounds. In the other branch, Lemmas~\ref{lem:targets} and~\ref{lem:modified} reduce every eccentricity to the first covering radius among $4\Delta+1$ synchronized rounds. Lemma~\ref{lem:detgrowth} implements each round without changing these sets. We now bound its total cost and choose the parameters.

\begin{proof}[Proof of Theorem~\ref{thm:main}]
The initialization and all shortest-path preprocessing take $\widetilde O(n^2/\Delta)$ time. In the large-diameter branch this includes the decomposition, its boundary distance rows, the target membership arrays, and the distance groups used for boundary insertions. The small-diameter branch omits this preprocessing beyond its first shortest-path computation.

Let $K_\ell$ be the total interval count at the beginning of round $\ell$, and let $I_\ell$ be its boundary insertion count. Lemma~\ref{lem:detgrowth} ensures $K_\ell=\widetilde O(n^2/t^{1/4})$ after each completed round. The same bound holds initially: the large-diameter branch starts with empty sets, while the small-diameter branch starts with $n$ singleton intervals, and $t^{1/4}\leq n$.

Each boundary--target occurrence is inserted at most once. Hence
$$
\sum_\ell I_\ell\leq n\sum_{P\in\mathcal P}|\partial P|
 =O(n^2\log(n+2)/\Delta)
 =\widetilde O(n^2/\Delta).
$$
For the ordinary-ball branch this sum is zero. There are $O(\Delta)$ rounds in either branch. Summing the per-round bound of Lemma~\ref{lem:detgrowth}, including the cost of writing intervals and extracting eccentricities, gives
\begin{equation}\label{eq:total-time}
\hfill
T(n)=\widetilde O\left(
 \frac{n^2}{\Delta}
 +\frac{\Delta n^2s^2}{t^{1/4}}
 +\frac{\Delta n^2}{s}
 +\Delta n^{7/4}t\right).
\hfill
\end{equation}

Set $\gamma=1/104$ and choose
$$
\Delta=\max\{\lceil n^\gamma\rceil,\lceil48\log(n+2)\rceil\},
\qquad
s=2^{\lfloor2\gamma\log n\rfloor},
\qquad
t=2^{\lceil24\gamma\log n\rceil}.
$$
Thus $s=\Theta(n^{2\gamma})$, $t=\Theta(n^{24\gamma})$, and $\Delta=\widetilde\Theta(n^\gamma)$. For all sufficiently large $n$, we have $48\log(n+2)\leq\Delta\leq n$. Moreover, $s\leq n^{2\gamma}\leq n^{6\gamma}\leq t^{1/4}$, and the power-of-two choices give $s\mid t\mid H$ and $t\leq H$. The condition $n\geq\lceil t^{1/4}\rceil$ also holds for $n\geq2$. The finitely many smaller input sizes can be handled by computing a shortest-path row from every vertex, which does not affect the asymptotic bound.

The exponents of the four terms in Equation~\ref{eq:total-time}, with polylogarithmic factors suppressed, are respectively
$$
2-\gamma,\qquad
2+\gamma+4\gamma-6\gamma=2-\gamma,\qquad
2+\gamma-2\gamma=2-\gamma,\qquad
\frac74+25\gamma=2-\gamma.
$$
The final equality is exactly the choice $\gamma=1/104$. Therefore $T(n)=\widetilde O(n^{2-1/104})$. All dictionaries, geometric structures, shortest-path computations, and spanning-tree computations are deterministic and have worst-case bounds as stated. Lemma~\ref{lem:lowcrossing} is used only as an existence statement in the analysis of a deterministically constructed tree. The recorded values are the eccentricities by the covering-radius characterizations above. Their maximum is the diameter and takes $O(n)$ additional time. The disconnected case and the one-vertex case were handled during initialization. This proves Theorem~\ref{thm:main}.
\end{proof}

\section{Conclusion}\label{sec:conclusion}

Chan, Chang, Gao, Kisfaludi-Bak, Le, and Zheng~\cite{ChanEtAl2025}
gave Las Vegas randomized algorithms for computing the exact diameter
and all eccentricities of unit-disk graphs in $O^*(n^{2-1/18})$ and
$O^*(n^{2-1/20})$ expected time, respectively. However, they left open
the question of whether the exact diameter of disk graphs can be
computed in truly subquadratic time. In this paper, we have resolved
this question by presenting a deterministic $\widetilde O(n^{2-1/104})$-time
algorithm for computing all eccentricities, and hence the exact
diameter, of disk graphs with arbitrary radii.

Throughout this paper, we work in the exact real-RAM model, which is
standard in computational geometry and has been widely used in
previous works on geometric intersection graphs. In this model,
arithmetic operations, comparisons, and the constant-degree algebraic
predicates needed by our algorithm take constant time. Our running-time
bounds count these operations and are not bit-complexity bounds for
rational coordinates of unbounded encoding length.

A natural direction for future work is to improve the running time
of our algorithm. In particular, it would be interesting to obtain
deterministic algorithms for disk graphs that match or improve the
known randomized bounds for unit-disk graphs. Another interesting
question is whether all eccentricities, and hence the exact diameter,
of pseudodisk graphs can be computed in deterministic truly
subquadratic time.

\paragraph*{Statement on AI usage} AI was not used to obtain any of the technical results in this article. It was used only for checking typographical and grammatical errors and for sentence modifications.

\bibliography{references}

\end{document}